\documentclass[12pt,a4paper]{article}
\usepackage[T1]{fontenc}
\usepackage{lmodern}
\usepackage[margin=2.5cm]{geometry}
\usepackage{amsmath,amssymb,amsthm,booktabs,array,bm}
\usepackage[hidelinks]{hyperref}
\hypersetup{pdftitle={Impure Quantum Locally Recoverable Codes from Multi-Level Affine Variety Codes on Products of Curves}}
\hypersetup{pdfauthor={Carlos Galindo, Olav Geil, Fernando Hernando, Ryutaroh Matsumoto}}
\newcommand{\F}{\mathbb F}
\newcommand{\wt}{\operatorname{wt}}
\newcommand{\Span}{\operatorname{span}}
\newcommand{\ev}{\operatorname{ev}}
\newcommand{\Tr}{\operatorname{Tr}}
\newcommand{\Supp}{\operatorname{Supp}}
\newcommand{\lm}{\operatorname{lm}}
\newcommand{\topc}{\operatorname{top}}
\newcommand{\sh}{\operatorname{sh}}
\newcommand{\RS}{\operatorname{RS}}
\newcommand{\exc}{\operatorname{exc}}
\newcommand{\Q}[1]{[\![#1]\!]}
\newcommand{\hdual}{\perp_h}
\newcommand{\cE}{\mathcal E}
\newcommand{\cX}{\mathcal X}
\newcommand{\cA}{\mathcal A}
\newcommand{\cY}{\mathcal Y}
\newcommand{\cN}{\mathcal N}
\newcommand{\cP}{\mathcal P}
\newcommand{\ot}{\otimes}
\newcommand{\rmin}{r_{\min}}
\newcommand{\kpart}{k_{\mathrm{part}}}
\newcommand{\klines}{k_{\mathrm{lines}}}
\newcommand{\va}{\bm{a}}
\newcommand{\vb}{\bm{b}}
\newcommand{\vc}{\bm{c}}
\newcommand{\ve}{\bm{e}}
\newcommand{\vh}{\bm{h}}
\newcommand{\vv}{\bm{v}}
\newcommand{\vx}{\bm{x}}
\newcommand{\vy}{\bm{y}}
\newcommand{\vlam}{\bm{\lambda}}
\newcommand{\vmu}{\bm{\mu}}
\newcommand{\valpha}{\bm{\alpha}}
\newcommand{\vzero}{\bm{0}}
\newcommand{\vone}{\bm{1}}
\newtheorem{theorem}{Theorem}[section]
\newtheorem{proposition}[theorem]{Proposition}
\newtheorem{lemma}[theorem]{Lemma}
\newtheorem{corollary}[theorem]{Corollary}
\theoremstyle{definition}
\newtheorem{definition}[theorem]{Definition}
\newtheorem{example}[theorem]{Example}
\theoremstyle{remark}
\newtheorem{remark}[theorem]{Remark}
\title{Impure Quantum Locally Recoverable Codes from\protect\\ Multi-Level Affine Variety Codes on Products of Curves}
\author{\normalsize Carlos Galindo$^{1}$\enspace Olav Geil$^{2}$\enspace Fernando Hernando$^{1}$\enspace Ryutaroh Matsumoto$^{3}$\\[0.6em]
\parbox{0.96\textwidth}{\centering\small
$^{1}$ Instituto Universitario de Matem\'aticas y Aplicaciones de Castell\'on and Departamento de Matem\'aticas, Universitat Jaume I, Campus de Riu Sec, 12071 Castell\'o, Spain\\
\href{mailto:galindo@uji.es}{\texttt{galindo@uji.es}}; \href{mailto:carrillf@uji.es}{\texttt{carrillf@uji.es}}\\[0.4em]
$^{2}$ Department of Mathematical Sciences, Aalborg University, Denmark\\
\href{mailto:olav@math.aau.dk}{\texttt{olav@math.aau.dk}}\\[0.4em]
$^{3}$ Department of Information and Communications Engineering,\\ Institute of Science Tokyo, Japan\\
\href{mailto:ryutaroh@ict.e.titech.ac.jp}{\texttt{ryutaroh@ict.e.titech.ac.jp}}}}
\date{December 12, 2026}
\begin{document}
\maketitle

\begin{abstract}
Galindo, Hernando, Mart\'in-Cruz and Matsumoto obtained impure quantum locally recoverable codes that exceed bounds for pure codes, from two-level monomial codes on planar grids, and Li, Li, Luo and Ling extended the construction to products of arbitrary subsets of the field and to several levels. We replace lines by curves, namely by extended norm-trace curves, the Hermitian curve included, and besides the CSS construction we treat the Hermitian construction, in which the evaluation points lie in $\F_{q^2}$. For nested pairs $\{\vzero\}\ne A_-\subsetneq A$ and $\{\vzero\}\ne B_-\subsetneq B$ of codes that are dual up to coordinate multipliers, the two-level code $(\F^{n_1}\otimes B_-)+(A\otimes B)$ yields, by the CSS construction, a quantum code whose distance is the product of the relative distances of the two pairs and in which every row is a recovery set for $d(B)-1$ erasures if $d(B)\ge2$. For admissible flags on curves and lines, an attained order bound and a property of the central footprint monomials give all parameters in closed form, and for the resulting impure codes with Reed--Solomon rows the minimum locality $\rmin(\delta)$ for $2\le\delta\le d(B)$. Multi-level codes, with a chain of codes on a product of curves and lines, are treated in the same framework for both constructions, giving exact distances for upper-half initial-segment chains on an admissible point set with Reed--Solomon rows, and explicit distance bounds (two-sided in the Euclidean case, and a lower bound with equality criteria in the Hermitian case) for general chains. For suitable $\ell$, $h$ and $D$ we obtain impure codes $\Q{q^2(2\ell+h),\,h(q^2-2D)+2,\,D(\ell+h)}_q$ attaining the bound of Guruswami, Kshirsagar and Trivedi. We also obtain codes $\Q{q^2,1,(u^4+2u+1)/4}_q$, $q=u^2$ odd, of minimum locality $(u+1)/2$ for $2\le\delta\le(u+1)/2$, where the Euclidean two-line grid construction with the same $q$, length and dimension needs $(u^2+1)/2$, and infinite families exceeding the pure Singleton-like bound.
\end{abstract}

\section{Introduction}\label{sec:intro}

\paragraph{Motivation: quantum local recovery and small-dimensional qudits.}
Classical locally recoverable codes (LRCs) repair a few erased symbols from a small subset of other symbols \cite{GHSY2012,PKLK2012}. Golowich and Guruswami \cite{GG2023} introduced \emph{quantum locally recoverable codes} (qLRCs) for designated single-erasure recovery, and Galindo, Hernando, Mart\'in-Cruz, and Matsumoto \cite{GHMM2026a} introduced the blockwise multiple-erasure condition of locality $(r,\delta)$: every physical qudit lies in a recovery set $K$ of size $\delta\le |K|\le r+\delta-1$ such that any $\delta-1$ erased qudits in $K$ are restored by a quantum operation acting solely on $K$, while the code provides global distance $d\ge\delta$ (often much larger than $\delta$).

In modular quantum computing and quantum memory, quantum local recovery addresses a key engineering bottleneck. Heralded \emph{erasure errors}---such as detectable photon loss in photonic architectures or leakage converted into located erasures in neutral-atom $^{171}\mathrm{Yb}$ Rydberg arrays, where circuit-level surface-code simulations show a substantial threshold increase \cite{Wu2022}---are an important failure mode across several platforms. Whereas global repair may access the entire code block, a qLRC confines routine erasure recovery to a subsystem of at most $r+\delta-1$ qudits \cite{GG2023,GHMM2026a}; when recovery sets are co-located within hardware modules, this locality can reduce inter-module communication and recovery footprint while preserving global error protection. Scientifically, designated-coordinate single-erasure local recoverability relaxes the quantum LDPC property \cite[Definition~32, Proposition~33, Corollary~34]{GG2023}, and local recovery exposes fundamental trade-offs among locality, rate, and distance.

Equally important is the \emph{local dimension} $q$ of physical qudits. Trapped ions, superconducting circuits, neutral atoms, and silicon photonics naturally possess multilevel structures \cite{Wang2020}, and programmable qudit processors have been demonstrated at small dimensions, including a universal trapped-ion processor up to dimension $7$ \cite{Ringbauer2022} and a programmable photonic two-ququart ($q=4$) processor \cite{Chi2022}. Relative to qubits ($q=2$), small-dimensional qudits offer denser encodings, shallower multi-control gate decompositions, native multilevel simulation \cite{Wang2020,Ringbauer2022}, and improved depolarised input-noise thresholds in quantum Reed--Muller magic-state distillation protocols numerically demonstrated for primes $5\le q\le 17$ \cite{Campbell2014}. On any device with at most $D\ge 2$ usable levels per carrier, an alphabet with $q>D$ cannot fit on one carrier and requires at least $\lceil\log_D q\rceil$ carriers per symbol (or a multi-carrier encoding \cite{GG2023}); thus explicit qLRCs over \emph{small qudit dimensions} ($q\in\{2,3,4,5,7,8,9\}$) remain directly relevant.

\paragraph{Problem addressed and existing literature.}
Known qLRC constructions use folded quantum Tamo--Barg, randomised, and AEL codes \cite{GG2023}, CSS codes \cite{LCEL2025}, good polynomials \cite{SRT2025}, matrix-product codes \cite{GHMR2026,CZ2026,ZC2026b}, Hermitian dual-containing near-MDS codes whose minimum-weight codeword supports (and those of their duals) form $t$-designs \cite{LLLLL2026}, and BCH/cyclic codes \cite{GHM2026,RB2026}. Small-alphabet availability varies sharply by family, leaving major gaps. Univariate Tamo--Barg-type constructions on a single affine subset of $\F_q$ (e.g., \cite[Construction~8]{SRT2025}, following \cite{TB2014}) satisfy $n\le q$ (while \cite[Theorem~11]{LCEL2025} combines local generalised Reed--Solomon blocks of size $r+1\le q$ into longer codes), and folded quantum Tamo--Barg codes in \cite{GG2023} use alphabet size $n^{O(r^2)}$, whereas the random and AEL constructions of \cite{GG2023} use alphabets of size $2^{O(r)}$ independent of $n$ with their rate/distance guarantees established for large block lengths. Small-alphabet qLRCs do exist from cyclic/BCH codes \cite{GHM2026,RB2026}, Hermitian codes from $t$-designs \cite{LLLLL2026}, and multi-line Cartesian products \cite{LLLLimp2026}; however, cyclic and BCH codes face arithmetic length constraints and focus mainly on pure codes (though \cite{RB2026} includes an impure cyclic example and \cite{ZC2026} obtains unbounded-length impure families at fixed small $q$ and fixed locality), while Euclidean products of $m\ge2$ lines over small $\F_q$ in \cite{LLLLimp2026} have their first-factor contribution to the quantum-distance upper bound \eqref{eq:cartbound} at most $U=\prod_{j=1}^m\frac{h_j+1}{2}$, so $U/N$ decays exponentially in $m$ (at most $(3/4)^m$ for $h_j\ge2$, and asymptotic to $2^{-m}$ for fixed $m$ as $\min_j h_j\to\infty$; Section~\ref{sec:matched}), and omit the Hermitian construction over $\F_{q^2}$.

A stabilizer code is \emph{impure} (degenerate) if it has a nonzero check of weight $s_*<d$. Galindo, Hernando, Mart\'in-Cruz, and Matsumoto \cite{GHMM2026b} showed that impure qLRCs can strictly exceed the pure Singleton-like bound of \cite{GHMM2026a} (subsequently extended to arbitrary pure codes in \cite{MS2026}) using two-level nested affine variety codes \cite{GHRG2018} on Euclidean planar grids over $\F_q$ (where distance is a \emph{relative} distance), subject to divisibility restrictions and $n\le q(r+\delta-1)$. Li, Li, Luo, and Ling \cite{LLLLimp2026} removed these restrictions using arbitrary subsets of $\F_q$ and multi-level chains on products of lines, attained the purity-free bound of Guruswami, Kshirsagar, and Trivedi \cite{GKT2026}, and determined minimum localities. Both \cite{GHMM2026b} and \cite{LLLLimp2026} use the Euclidean CSS construction over $\F_q$ (\cite[Section~2.3]{GHMM2026b} formulates a general Hermitian construction but applies it to its CSS examples only via scalar extension). Zhou and Cao obtained impure CSS and Hermitian families from optimal classical LRCs \cite[Theorems~4.9 and~4.12]{ZC2026} and from nested matrix-product codes \cite[Theorems~5.6 and~5.9, (5.6)--(5.7)]{ZC2026b}. Inspired by classical algebraic-curve \cite{BTV2017,MT2018,MTT2020}, affine-variety \cite{GHM2020}, and monomial-Cartesian \cite{LMS2020} LRCs, we \emph{construct impure (and pure) quantum $(r,\delta)$-LRCs from two-level and multi-level evaluation codes on products of curves and lines over $\F_q$ (Euclidean) and $\F_{q^2}$ (Hermitian), achieving long lengths, high dimensions, large distances, and small localities even over small qudit dimensions.}

\paragraph{How the problem is addressed.}
We separate the algebraic array mechanism from one-factor curve codes and extend both to multi-level chains. In Section~\ref{sec:twolevel}, for nested codes $\{\vzero\}\ne A_-\subsetneq A\subseteq\F^{n_1}$ and $\{\vzero\}\ne B_-\subsetneq B\subseteq\F^{n_2}$ with $A^\perp=\vlam_1 A_-$ and $B^\perp=\vlam_2 B_-$, the two-level code $E(A)=(\F^{n_1}\ot B_-)+(A\ot B)$ satisfies $d(E(A)\setminus E(A_-))=d(A\setminus A_-)\,d(B\setminus B_-)$ and $E(A)^\perp=(\vlam_1\ot\vlam_2)E(A_-)$ (Theorems~\ref{thm:dist} and~\ref{thm:dual}). This yields quantum codes of length $n_1n_2$ via the Euclidean CSS construction over $\F_q$ and, when $B_-^{(q)}=B_-$, $A_-^{(q)}\subseteq A$, and each $\vlam_i^{q-1}$ is constant across coordinates ($i=1,2$), via the Hermitian construction over $\F_{q^2}$ (Theorem~\ref{thm:quantum}), with row recovery sets for $d(B)-1$ erasures when $d(B)\ge2$ (Proposition~\ref{prop:rows}), impurity whenever $d(B_-)<d$, and exact minimum locality $\rmin(\delta)=k_2$ for MDS rows whenever $2\le\delta\le d(B)$ and $k_2+1\le d(A_-)(n_2-k_2+1)$ (Theorem~\ref{thm:minloc}). In Section~\ref{sec:onefactor}, for unions of complete fibres of $C_{ab}$ curves with $N$ points, let $C_k$ be the evaluation code of the first $k$ footprint monomials in weighted degree order. We prove a closed-form Feng--Rao order bound $\sigma(M)$ (Proposition~\ref{prop:order}) attained for separated-variable curves $V(Y)=U(X)$ with one full level set---including all extended norm-trace and Hermitian curves (Theorem~\ref{thm:sharp}, Proposition~\ref{prop:ent})---prove multiplier duality $C_k^\perp=\vlam C_{N-k}$ (Proposition~\ref{prop:flagdual}), and characterise duality for all decreasing monomial sets (Theorem~\ref{thm:dualdec}, Corollary~\ref{cor:separated}). A \emph{central property} of central footprint monomials (Proposition~\ref{prop:central}) replaces monotonicity on curves and gives $d(C_k\setminus C_{N-k})=d(C_k)<d(C_{N-k})$ for $N/2<k<N$ on all \emph{admissible} point sets (Definition~\ref{def:admissible}). Combining Sections~\ref{sec:twolevel}--\ref{sec:onefactor} yields Theorem~\ref{thm:main} ($\Q{n_1n_2,(2k_1-n_1)(2k_2-n_2),d(C_{k_1})\,d(C_{k_2})}_q$), infinite families exceeding the pure bound (Propositions~\ref{prop:whole}--\ref{prop:fibre}), and a binary family on $H_2\times H_2$ (Proposition~\ref{prop:binary}). Section~\ref{sec:multilevel} extends both constructions to multi-level codes $(\F^{n_1}\ot B_0)+\sum_{i=1}^h A_i\ot B_i$ from chains $A_1\supseteq\cdots\supseteq A_h$ on products of curves and lines paired with Reed--Solomon flags (Proposition~\ref{prop:mlbasic}, Theorem~\ref{thm:decchain}, Corollary~\ref{thm:curvechain}).

\paragraph{Advantages over existing literature.}
Relative to line-product qLRCs \cite{GHMM2026b,LLLLimp2026}:
\begin{itemize}
\setlength{\itemsep}{0pt}
\setlength{\parskip}{0pt}
\item \emph{Longer codes and higher dimensions over small qudit dimensions.} Euclidean planar grids over $\F_q$ have length at most $q(r+\delta-1)$ for row locality $(r,\delta)$; a Hermitian curve raises this to $q^{3/2}(r+\delta-1)$ over $\F_q$ when $q$ is a square and to $q^3(r+\delta-1)$ over $\F_{q^2}$ for any prime power $q$, with extended norm-trace curves over $\F_{q^2}$ allowing even more points when $q$ is a proper prime power ($3$ to $9$ times longer than Euclidean grids in three examples of Section~\ref{sec:longer}). Our constructions populate small dimensions $q\in\{2,3,4,5,7,8,9\}$ (Hermitian examples in Tables~\ref{tab:herm}--\ref{tab:three} for $q\in\{2,3,4,5,7\}$, Euclidean examples in Tables~\ref{tab:line}--\ref{tab:whole}, \ref{tab:chains}--\ref{tab:three} for $q\in\{4,8,9\}$, and Theorem~\ref{thm:family} for every prime power $q\ge3$), including binary $\Q{32,12,4}_2$ and $\Q{64,k,4}_2$, ternary impure codes up to length $2187$ (e.g., $\Q{27,5,6}_3$, $\Q{405,111,12}_3$, $\Q{2187,695,12}_3$), and quaternary impure codes up to length $16384$ (e.g., $\Q{64,26,6}_4$, $\Q{256,112,8}_4$, $\Q{16384,7900,28}_4$). In every Hermitian row of Tables~\ref{tab:chains}--\ref{tab:three} admitting a code in \cite[Definition~12]{LLLLimp2026}, our best code beats every such competitor in dimension at the same alphabet, length, row locality, and distance $\ge d$ (none exists at $q=3, n=405$).
\item \emph{Quadratic locality reduction and nearly double distance.} For odd $q=u^2$, length $q^2$, and $k=1$, the Hermitian-curve/trace-fibre code $\Q{q^2,1,(u^4+2u+1)/4}_q$ gives $\rmin(\delta)=(u+1)/2$ for $2\le\delta\le(u+1)/2$, versus $(u^2+1)/2$ on the Euclidean two-line grid (losing $(u^2-u)/2$ in distance), and at row size $u$ nearly doubles the best distance in \cite[Definition~12]{LLLLimp2026} at length $q^2$ for large $u$ (Proposition~\ref{prop:matched}, Table~\ref{tab:matched}).
\item \emph{Optimal impure codes with $q$-fold longer lengths via Hermitian chains.} Frobenius coupling between levels $i$ and $h+1-i$ lets Hermitian chains surpass the initial-segment two-level codes of Theorem~\ref{thm:main}---reaching distances unattainable by them on curves such as $H_4\times T_4$ (Remark~\ref{rem:mlfrob}(iv), Table~\ref{tab:chains}) and raising dimension at two-level distances---and on $\F_{q^2}\times\cY$ yields impure codes $\Q{q^2(2\ell+h),\,h(q^2-2D)+2,\,D(\ell+h)}_q$ attaining \cite{GKT2026} (Theorem~\ref{thm:family}), which for $h\ge2$ have a first factor of $q^2$ points instead of at most $q$ in \cite[Theorem~25]{LLLLimp2026} (and \cite[Lemma~21]{LLLLimp2026} when $q=2D$).
\item \emph{Exceeding pure bounds, whole-curve recovery, and multi-level gains.} Two infinite families (Propositions~\ref{prop:whole}--\ref{prop:fibre}) and Hermitian codes (Table~\ref{tab:herm} and selected members of Theorem~\ref{thm:family}, such as $\Q{294,88,12}_7$ in Table~\ref{tab:chains}) strictly exceed the pure Singleton-like bound \cite{MS2026}. Whole curves give non-MDS recovery sets longer than $q$, and chains raise dimension (e.g., $\Q{4096,4,912}_{64}$ to $k=94$; Table~\ref{tab:chains}).
\end{itemize}

\paragraph{Relation to prior work, scope, and organisation.}
This work extends \cite{GHMM2026b,LLLLimp2026} from Euclidean line products to products of curves and lines under Euclidean and Hermitian duality: Theorem~\ref{thm:main} recovers the parameters of \cite{GHMM2026b} (using coordinate multipliers whenever the characteristic $p$ fails to divide both $n_1$ and $n_2$, i.e., $p\nmid\gcd(n_1,n_2)$) and proper constant-chain codes ($k_1<n_1$) of \cite{LLLLimp2026} on two lines (Section~\ref{sec:twolines}; Corollary~\ref{thm:curvechain} includes $k_1=n_1$), Theorem~\ref{thm:decchain} generalises \cite[(14)--(15)]{LLLLimp2026} via $\sigma$, and the parity-check/Reed--Solomon Hermitian case---for even length $2t\ge4$, parity-check code $A$, $A_-=\Span\{(1,-1,\ldots,1,-1)\}$, and $B_-=\RS_{q-r}\subset B=\RS_r$ on $\F_q\subset\F_{q^2}$ with $\delta=q-r+1$ and $\delta<r+1<2\delta$---recovers the impure parameters of \cite[Theorem~4.12, (4.22)]{ZC2026}. Our curve analysis builds on \cite{GH2000,GP2002,AG2008,Geil2003,BO2007,CLM2024,CLMS2025}. Comparisons are with line-product codes \cite{GHMM2026b,LLLLimp2026}, not all qLRCs \cite{GHM2026,RB2026}; exceeding \cite{MS2026} rules out pure codes but is distinct from optimality for \cite{GKT2026} (reported in Tables~\ref{tab:line}--\ref{tab:herm}, \ref{tab:chains}--\ref{tab:three}), and whole-curve localities are guarantees in general. Section~\ref{sec:prelim} reviews preliminaries; Sections~\ref{sec:twolevel}--\ref{sec:codes} develop two-level and curve codes; Section~\ref{sec:multilevel} treats multi-level codes; and Section~\ref{sec:grid} compares with line products.

\section{Quantum codes, locality and two bounds}\label{sec:prelim}
\subsection{Codes and relative distances}\label{sec:notation}
Throughout, $\F$ denotes a finite field, $\F^\times=\F\setminus\{0\}$ is its set of nonzero elements, and all codes are linear. We denote vectors by bold letters and their entries by the corresponding ordinary letters, so that $\vc\in\F^n$ has the entries $c_i$, or $c(P)$ when the coordinates are indexed by points. The all-zero and the all-one vector are $\vzero$ and $\vone$. For $\vc\in\F^n$ let $\wt(\vc)$ be its Hamming weight and $\Supp(\vc)$ its support. For a set $W\subseteq\F^n$ let $d(W)$ be the smallest weight of a nonzero vector of $W$, and $d(W)=\infty$ if there is none; likewise the minimum of an empty set of numbers is $\infty$. Thus $d(C)$ is the minimum distance of a code $C\ne\{\vzero\}$, and for codes $C_2\subsetneq C_1$ the number $d(C_1\setminus C_2)$ is their \emph{relative distance}, the first relative generalized Hamming weight of \cite{LMHC2005}. Two obvious facts will be used repeatedly:
\begin{equation}\label{eq:reldist}
 d(C_1)=\min\{d(C_2),\,d(C_1\setminus C_2)\},\qquad
 d(C_1\setminus C_2)=d(C_1)\ \text{ if } d(C_1)<d(C_2).
\end{equation}
A \emph{multiplier} is a vector $\vv\in(\F^\times)^n$. For $\vc\in\F^n$ let $\vv\vc$ be the coordinatewise product and $\vv C=\{\vv\vc:\vc\in C\}$; powers of multipliers are taken coordinatewise. Scaling by a multiplier preserves weights and supports, and $(\vv C)^\perp=\vv^{-1}C^\perp$ for the Euclidean dual. Over $\F_{q^2}$ write $\vc^{(q)}$ for the coordinatewise $q$th power. The Hermitian dual of $C$ is $C^{\hdual}=(C^\perp)^{(q)}$, and $C^{(q)}$ has the same weights as $C$. Hence, if $C_2$ and $C_2^{(q)}$ both lie in a code $C_1$, then $C_1\setminus C_2$ and $C_1\setminus C_2^{(q)}$ contain the same number of words of each weight, so that $d(C_1\setminus C_2^{(q)})=d(C_1\setminus C_2)$. For a set $K$ of coordinates, $\pi_K(C)=\{\vc|_K:\vc\in C\}$ is the punctured code and $\sh_K(C)=\{\vc|_K:\vc\in C,\ \Supp(\vc)\subseteq K\}$ the shortened code.

\subsection{Quantum codes from nested classical codes}
An $\Q{n,k,d}_q$ quantum code encodes $k$ qudits of dimension $q$ into $n$ qudits and has distance $d$. We use only the following standard constructions of stabilizer codes \cite{CS1996,Steane1996,AK2001,KKKS2006}; see \cite{GHRG2018,GHMMEA2026} for the formulation with relative distances.

\begin{proposition}[CSS and Hermitian constructions]\label{prop:constructions}\leavevmode
\begin{enumerate}
\item[\textup{(a)}] Let $C_1,C_2\subseteq\F_q^n$ satisfy $C_2^\perp\subsetneq C_1$. Then there is an $\Q{n,\dim C_1+\dim C_2-n,d}_q$ code with $d=\min\{d(C_1\setminus C_2^\perp),\,d(C_2\setminus C_1^\perp)\}$. Its check codes are $C_1^\perp$ and $C_2^\perp$.
\item[\textup{(b)}] Let $C\subseteq\F_{q^2}^n$ satisfy $C^{\hdual}\subsetneq C$. Then there is an $\Q{n,2\dim C-n,d(C\setminus C^{\hdual})}_q$ code. Its check code is $C^{\hdual}$.
\end{enumerate}
\end{proposition}
We call $C_1,C_2$, respectively $C$, the \emph{constituents}. The case $C_1=C_2$ of (a) is the single-code CSS construction. Let $s_*$ be the smallest weight of a nonzero check word, that is, $s_*=\min\{d(C_1^\perp),d(C_2^\perp)\}$ in (a) and $s_*=d(C^{\hdual})$ in (b). The quantum code is \emph{pure} if $s_*\ge d$ and \emph{impure} otherwise.

\subsection{Local recovery}
\begin{definition}\label{def:locality}
Let $\delta\ge2$. A classical code $C$ has \emph{locality $(r,\delta)$} if every coordinate lies in a set $K$ with $\delta\le\#K\le r+\delta-1$ such that $\pi_K(C)$ has no nonzero word of weight less than $\delta$. Any $\delta-1$ erased coordinates in $K$ are then determined by the remaining coordinates of $K$, and we call $K$ a \emph{classical recovery set} for $\delta-1$ erasures.

A quantum code has \emph{locality $(r,\delta)$} if every coordinate lies in a set $K$ with $\delta\le\#K\le r+\delta-1$ that is a \emph{recovery set} for $\delta-1$ erasures: for every $I\subseteq K$ with $\#I=\delta-1$ there is a quantum operation acting only on the qudits in $K$ that restores every code state after the qudits in $I$ have been erased \cite{GHMM2026a}. For $2\le\delta\le d$ we write $\rmin(\delta)$ for the least $r$ such that the code has locality $(r,\delta)$.
\end{definition}

For the codes of Proposition~\ref{prop:constructions} recovery sets are characterised classically \cite[Theorems 24 and 25 and Proposition 26]{GHMM2026a}. In the following form, part (a) is \cite[Theorem 7]{LLLLimp2026}, and part (b) follows in the same way from the criterion \cite[Theorem 2.8]{GHMMEA2026}.

\begin{proposition}[Recovery sets]\label{prop:criterion}
Consider a code of Proposition~\ref{prop:constructions} and a set $K$ of at least $\delta$ coordinates. Then $K$ is a recovery set for $\delta-1$ erasures if and only if every word of weight less than $\delta$ of a punctured constituent lies in the corresponding shortened check code. In case \textup{(a)} this means
\[
 \{\vc\in\pi_K(C_1):\wt(\vc)<\delta\}\subseteq\sh_K(C_2^\perp)\quad\text{and}\quad
 \{\vc\in\pi_K(C_2):\wt(\vc)<\delta\}\subseteq\sh_K(C_1^\perp),
\]
and in case \textup{(b)} it means $\{\vc\in\pi_K(C):\wt(\vc)<\delta\}\subseteq\sh_K(C^{\hdual})$.
\end{proposition}

For CSS codes, parts (ii) and (iii) of the following corollary are \cite[Corollary 8]{LLLLimp2026} and the argument in the proof of \cite[Theorem 19]{LLLLimp2026}.

\begin{corollary}\label{cor:recovery}
Consider a code of Proposition~\ref{prop:constructions}.
\begin{enumerate}
\item[\textup{(i)}] A common classical recovery set of the constituents is a recovery set of the quantum code.
\item[\textup{(ii)}] If $\delta\le s_*$, the converse holds.
\item[\textup{(iii)}] If $2\le\delta\le s_*$, every recovery set for $\delta-1$ erasures has at least $s_*+\delta-2$ elements. Hence $\rmin(\delta)\ge s_*-1$ for $2\le\delta\le\min\{d,s_*\}$.
\end{enumerate}
\end{corollary}
\begin{proof}
(i) The sets on the left in Proposition~\ref{prop:criterion} are then $\{\vzero\}$. (ii) A nonzero word of a shortened check code extends by zeros to a check word, so its weight is at least $s_*\ge\delta$. The criterion therefore says that the punctured constituents have no nonzero word of weight less than $\delta$. (iii) Let $K$ be a recovery set and $C$ a constituent, and put $D=\pi_K(C)$. By (ii), $D$ has no nonzero word of weight less than $\delta$, so $\dim D\le\#K-\delta+1$ by the Singleton bound, and the dual $D^\perp$ of $D$ in $\F^K$ is not zero. A word $\vh$ of $D^\perp$, extended by zeros, lies in $C^\perp$, and $\vh$ or $\vh^{(q)}$ is a check word. Hence $s_*\le d(D^\perp)\le\dim D+1\le\#K-\delta+2$, again by the Singleton bound.
\end{proof}

\subsection{Two bounds}
\begin{proposition}\label{prop:bounds}
Let an $\Q{n,k,d}_q$ code with $k>0$ have locality $(r,\delta)$.
\begin{enumerate}
\item[\textup{(a)}] \textup{\cite[Theorem 19, (22), and Corollary 20, (25)]{MS2026}} If the code is pure, then
\begin{equation}\label{eq:exc}
 \exc(n,k,d;r,\delta):=\frac{n+k}{2}+d+\left(\left\lceil\frac{n+k}{2r}\right\rceil-1\right)(\delta-1)-n-1\ \le\ 0 .
\end{equation}
\item[\textup{(b)}] \textup{\cite[Theorem 2.10]{GKT2026}} If the coordinates are partitioned into recovery sets of size $r+\delta-1$, then
\begin{equation}\label{eq:part}
 k\ \le\ \kpart:=n-2(d-1)-2(\delta-1)\left(\frac{n}{r+\delta-1}-\left\lceil\frac{d-1}{r}\right\rceil\right).
\end{equation}
\end{enumerate}
\end{proposition}
Bound (a) extends the pure Singleton-like bound of \cite{GHMM2026a}. In \cite{MS2026} it is proved for arbitrary quantum codes $Q$, with $k=\log_q\dim Q$, that are pure in the sense that $\Pi E\Pi=0$ for the projector $\Pi$ onto $Q$ and every error $E$ of a tensor-product operator basis built from a Hilbert--Schmidt orthogonal unitary one-site basis containing $I$, with $0<\wt(E)<d$; for the codes of Proposition~\ref{prop:constructions} this means $s_*\ge d$. A positive \emph{excess} $\exc$ therefore excludes every pure code with the same parameters and locality. Bound (b) needs no purity; for $\delta=2$ it is due to \cite{GG2023}. For $\delta\ge3$ its right side is not monotone in $d$. Following \cite{LLLLimp2026}, we call a code with such a partition \emph{optimal} for \eqref{eq:part} if the bound fails when $d$ is replaced by $d+1$.

\section{The two-level code}\label{sec:twolevel}
\subsection{Definition and distances}
Let $A\subseteq\F^{n_1}$ and $B_-\subsetneq B\subseteq\F^{n_2}$ be codes with $A\ne\{\vzero\}$ and $B_-\ne\{\vzero\}$. We regard $\F^{n_1}\ot\F^{n_2}$ as the space of arrays with $n_1$ rows and $n_2$ columns; $\vx\ot \vy$ is the array with entries $x_Py_Q$, whose rows are multiples of $\vy$. For a position $P$ of the first factor, $\ve_P\in\F^{n_1}$ denotes the unit vector with entry $1$ at $P$ and $0$ elsewhere, so that $\ve_P\ot\vy$ is the array with row $\vy$ at position $P$ and zero rows elsewhere. The \emph{two-level code} is
\begin{equation}\label{eq:E}
 E(A)=(\F^{n_1}\ot B_-)+(A\ot B).
\end{equation}
Fix a basis $\vb_1,\ldots,\vb_m$ of $B$ whose first $\ell$ vectors form a basis of $B_-$. Every array with rows in $B$ is $\sum_{j=1}^m \va_j\ot \vb_j$ for unique $\va_j\in\F^{n_1}$, and its row at position $P$ is $\sum_ja_j(P)\,\vb_j$. Since the generators $\ve_P\ot \vb$ with $\vb\in B_-$ and $\va\ot \vb$ with $\va\in A$, $\vb\in B$ of \eqref{eq:E} have this form with $\va_j\in A$ for $j>\ell$,
\begin{equation}\label{eq:expansion}
 E(A)=\Bigl\{\sum_{j=1}^m \va_j\ot \vb_j:\ \va_j\in\F^{n_1}\text{ for }j\le\ell,\ \ \va_j\in A\text{ for }j>\ell\Bigr\}.
\end{equation}
Consequently $\dim E(A)=n_1\ell+(m-\ell)\dim A$, we have $E(A')\subseteq E(A)$ if and only if $A'\subseteq A$, and
\begin{equation}\label{eq:rows}
 \text{the row at $P$ lies in $B_-$ if and only if $a_j(P)=0$ for all $j>\ell$.}
\end{equation}

\begin{theorem}[Distances]\label{thm:dist}
Let $A_0\subsetneq A$ be a subcode. Then
\begin{align}
 d(E(A))&=\min\{d(B_-),\,d(A)\,d(B)\},\label{eq:ordinary}\\
 d\bigl(E(A)\setminus E(A_0)\bigr)&=d(A\setminus A_0)\,d(B\setminus B_-).\label{eq:relative}
\end{align}
\end{theorem}
\begin{proof}
Let $\vc=\sum_j\va_j\ot \vb_j\in E(A)$ as in \eqref{eq:expansion}. If $\vc\notin E(A_0)$, then $\va_j\in A\setminus A_0$ for some $j>\ell$. So $a_j(P)\ne0$ for at least $d(A\setminus A_0)$ positions $P$, and by \eqref{eq:rows} the rows at these positions lie in $B\setminus B_-$ and have weight at least $d(B\setminus B_-)$. This gives the lower bound in \eqref{eq:relative}. It is attained by $\vc=\va\ot \vb$ with $\va\in A\setminus A_0$ and $\vb\in B\setminus B_-$ of minimum weights: if $\vb=\sum_j\beta_j\vb_j$, then $\vc=\sum_j(\beta_j\va)\ot \vb_j$, and $\beta_j\va\notin A_0$ for some $j>\ell$.

For \eqref{eq:ordinary} let $\vc\ne\vzero$. If $\va_j=\vzero$ for all $j>\ell$, all rows lie in $B_-$ and $\wt(\vc)\ge d(B_-)$. Otherwise some $\va_j$ with $j>\ell$ is a nonzero word of $A$, so at least $d(A)$ rows are nonzero words of $B$ and $\wt(\vc)\ge d(A)\,d(B)$. Both values occur: for $\ve_P\ot \vb$ with $\vb\in B_-$ of weight $d(B_-)$, and for $\va\ot \vb$ with $\va\in A$ and $\vb\in B$ of minimum weights.
\end{proof}

\begin{remark}\label{rem:lit}
Formula \eqref{eq:ordinary} is the distance formula for nested matrix-product codes \cite{BN2001,HLR2009,GHR2015b}. If $B$ and $B_-$ are Reed--Solomon codes of complementary dimensions, formula \eqref{eq:relative} is \cite[Lemma 14(2)]{LLLLimp2026}, which allows arbitrary $A_0\subsetneq A$ and, more generally, chains of such pairs; chains are the subject of Section~\ref{sec:multilevel}. Here $B_-\subsetneq B$ are arbitrary as well. For the codes of Theorem~\ref{thm:main} both formulas can also be read from coset-distance multiplicativity and the one-factor order bounds on the product of the point sets, which generalises the footprint-bound argument used for grids in \cite{GHMM2026b}; see Section~\ref{sec:product}.
\end{remark}

\subsection{Duality and the quantum codes}
\begin{theorem}[Duality]\label{thm:dual}
Let $A_-\subsetneq A\subseteq\F^{n_1}$ and $B_-\subsetneq B\subseteq\F^{n_2}$, and suppose that $A^\perp=\vlam_1A_-$ and $B^\perp=\vlam_2B_-$ for multipliers $\vlam_1,\vlam_2$. Then $E(A)^\perp=\vlam E(A_-)$ with $\vlam=\vlam_1\ot\vlam_2$.
\end{theorem}
\begin{proof}
The inner product of $\vx\ot \vy$ and $\vx'\ot \vy'$ is $(\vx\cdot \vx')(\vy\cdot \vy')$. The code $E(A)$ is spanned by the arrays $\ve_P\ot \vb_-$ and $\va\ot \vb$, and $\vlam E(A_-)$ by the arrays $\ve_{P'}\ot\vlam_2\vb_-'$ and $\vlam_1\va_-\ot\vlam_2\vb'$, where $\vb_-,\vb_-'\in B_-$, $\vb,\vb'\in B$, $\va\in A$, $\va_-\in A_-$. A pair of generators involving $\vb_-$ or $\vb_-'$ is orthogonal because $\vlam_2B_-=B^\perp$ is orthogonal to $B\supseteq B_-$. The remaining pairs are orthogonal because $\va\cdot\vlam_1\va_-=0$. Finally $\dim E(A)+\dim E(A_-)=2n_1\ell+(m-\ell)n_1=n_1n_2$, since $\dim A+\dim A_-=n_1$ and $\ell+m=n_2$.
\end{proof}

\begin{theorem}[The quantum codes]\label{thm:quantum}
Let $\{\vzero\}\ne A_-\subsetneq A\subseteq\F^{n_1}$ and $\{\vzero\}\ne B_-\subsetneq B\subseteq\F^{n_2}$ satisfy $A^\perp=\vlam_1A_-$ and $B^\perp=\vlam_2B_-$ for multipliers $\vlam_1,\vlam_2$. Put $\vlam=\vlam_1\ot\vlam_2$ and $k=(\dim A-\dim A_-)(\dim B-\dim B_-)$.
\begin{enumerate}
\item[\textup{(a)}] \textup{(Euclidean construction.)} Let $\F=\F_q$. The constituents $C_1=E(A)$ and $C_2=\vlam E(A)$ give, by Proposition~\ref{prop:constructions}\textup{(a)}, a quantum code with parameters
\[
 \Q{n_1n_2,\ k,\ d(A\setminus A_-)\,d(B\setminus B_-)}_q .
\]
If $\vlam=c\vv^2$ for a constant $c$ and a multiplier $\vv$, the single constituent $\vv E(A)$ gives the same parameters.
\item[\textup{(b)}] \textup{(Hermitian construction.)} Let $\F=\F_{q^2}$ and suppose that all entries of $\vlam_1^{q-1}$ are equal, and likewise for $\vlam_2^{q-1}$. Then there is a multiplier $\vv$ such that $C=\vv E(A)$ has $C^{\hdual}=\vv\,E(A_-)^{(q)}$. Moreover $C^{\hdual}\subseteq C$ if and only if
\begin{equation}\label{eq:frob}
 B_-^{(q)}=B_-\quad\text{and}\quad A_-^{(q)}\subseteq A .
\end{equation}
In that case Proposition~\ref{prop:constructions}\textup{(b)} gives a quantum code with the parameters of \textup{(a)}.
\end{enumerate}
In both cases the smallest weight of a nonzero check word is
\begin{equation}\label{eq:sstar}
 s_*=\min\{d(B_-),\,d(A_-)\,d(B)\}.
\end{equation}
\end{theorem}
\begin{proof}
\leavevmode\par
(a) By Theorem~\ref{thm:dual} and $(\vv C)^\perp=\vv^{-1}C^\perp$ we have $C_2^\perp=E(A_-)\subsetneq C_1$ and $C_1^\perp=\vlam E(A_-)\subsetneq C_2$. The dimension is $2\dim E(A)-n_1n_2=\dim E(A)-\dim E(A_-)=k$ by \eqref{eq:expansion}. Both relative distances equal $d(E(A)\setminus E(A_-))$, which is given by \eqref{eq:relative}. The check codes are scalings of $E(A_-)$, so \eqref{eq:sstar} is \eqref{eq:ordinary} for $A_-$. If $\vlam=c\vv^2$, then $(\vv E(A))^\perp=\vv^{-1}\vlam E(A_-)=\vv E(A_-)$.

(b) By hypothesis $\vlam=c\vmu$ with a constant $c$ and a multiplier $\vmu$ with entries in $\F_q^\times$. As the norm $\F_{q^2}^\times\to\F_q^\times$ is onto, there is $\vv$ with $\vv^{q+1}=\vmu$, and then
\[
 C^{\hdual}=\bigl(\vv^{-1}\vlam E(A_-)\bigr)^{(q)}=\vv^{-q}\vmu\,E(A_-)^{(q)}=\vv\,E(A_-)^{(q)} .
\]
Now $E(A_-)^{(q)}=(\F^{n_1}\ot B_-^{(q)})+(A_-^{(q)}\ot B^{(q)})$, and $B^{(q)}=(\vlam_2^qB_-^{(q)})^\perp=(\vlam_2B_-^{(q)})^\perp$ because $\vlam_2^q$ is a constant multiple of $\vlam_2$. If $B_-^{(q)}=B_-$, then $B^{(q)}=B$ and $E(A_-)^{(q)}=E(A_-^{(q)})$, which lies in $E(A)$ exactly when $A_-^{(q)}\subseteq A$. Conversely let $E(A_-)^{(q)}\subseteq E(A)$. Choose $P$ with $\ve_P\notin A$, which is possible as $A\ne\F^{n_1}$, and let $\vb\in B_-^{(q)}$. Then $\ve_P\ot \vb\in E(A)$, so $\vb=\sum_j\beta_j\vb_j\in B$ and $\beta_j\ve_P\in A$ for $j>\ell$ by \eqref{eq:expansion}. Hence $\beta_j=0$ for $j>\ell$, that is, $\vb\in B_-$. So $B_-^{(q)}=B_-$, and $A_-^{(q)}\subseteq A$ follows as before. Under \eqref{eq:frob} the check code is $\vv E(A_0)$ with $A_0=A_-^{(q)}\subsetneq A$. The parameters follow from \eqref{eq:expansion} and Theorem~\ref{thm:dist}, using $d(A_-^{(q)})=d(A_-)$ and $d(A\setminus A_-^{(q)})=d(A\setminus A_-)$ (Section~\ref{sec:notation}).
\end{proof}

By \eqref{eq:sstar} these codes always have a check of weight $d(B_-)$ supported in one row, namely a scaling of $\ve_P\ot \vb$ with $\vb\in B_-$. They are impure as soon as $d(B_-)$ is smaller than the quantum distance.

\subsection{Locality}
\begin{proposition}[Row locality]\label{prop:rows}
Consider a code of Theorem~\ref{thm:quantum} and let $d(B)\ge2$. A set $K$ of at least $\delta\ge2$ positions in one row is a recovery set for $\delta-1$ erasures whenever $\pi_K(B)$ has no nonzero word of weight less than $\delta$. In particular every row is a recovery set for $d(B)-1$ erasures, and the code has locality $(n_2-d(B)+1,\,d(B))$, which we call its \emph{row locality}.
\end{proposition}
\begin{proof}
The rows of the words of $E(A)$ lie in $B$, so the rows of the constituents lie in scalings of $B$. Apply Corollary~\ref{cor:recovery}(i).
\end{proof}

\begin{theorem}[Minimum locality for MDS rows]\label{thm:minloc}
In Theorem~\ref{thm:quantum} let $B$ be an MDS code of dimension $k_2$ with $n_2/2<k_2<n_2$, and suppose that
\begin{equation}\label{eq:minloccond}
 k_2+1\le d(A_-)\,(n_2-k_2+1).
\end{equation}
Then $s_*=k_2+1$ and $\rmin(\delta)=k_2$ for every $2\le\delta\le n_2-k_2+1$.
\end{theorem}
\begin{proof}
The code $B_-=\vlam_2^{-1}B^\perp$ is MDS of dimension $n_2-k_2$. Thus $d(B)=n_2-k_2+1$ and $d(B_-)=k_2+1$, and \eqref{eq:sstar} and \eqref{eq:minloccond} give $s_*=k_2+1$. Let $2\le\delta\le n_2-k_2+1$. Then $\delta\le s_*$, and $\delta$ does not exceed the quantum distance, which is at least $d(B\setminus B_-)\ge d(B)$. Corollary~\ref{cor:recovery}(iii) gives $\rmin(\delta)\ge k_2$. Conversely, any $k_2+\delta-1$ positions of a row carry a punctured code of $B$ that is MDS of dimension $k_2$, hence of distance $\delta$. By Proposition~\ref{prop:rows} they form a recovery set of size $k_2+\delta-1$.
\end{proof}
The theorem gives a minimum over all recovery sets, not only over those contained in a row. For products of lines and the Euclidean construction, Proposition~\ref{prop:rows} and Theorem~\ref{thm:minloc} are \cite[Lemma 17 and Theorem 19]{LLLLimp2026}, where minimum localities are also determined for larger $\delta$. Condition \eqref{eq:minloccond} holds for every impure code with $d(A\setminus A_-)\le d(A_-)$: the distance is then at most $d(A_-)\,d(B)$, so impurity forces $s_*=d(B_-)=k_2+1<d(A_-)\,d(B)$.

\section{Evaluation codes on lines and curves}\label{sec:onefactor}
This section provides nested pairs with the properties required in Section~\ref{sec:twolevel}. The codes are affine variety codes \cite{FL1998,Geil2008}, and the arguments are those of the footprint bound \cite{GH2000} and of order domain theory \cite{HLP1998,GP2002,AG2008} in the special case of $C_{ab}$ curves.

\subsection{Point sets, footprint and weights}\label{sec:setting}
Let $a\ge1$ and $b\ge1$ be coprime integers and consider a $C_{ab}$ curve \cite{Miura1992,MatsumotoCab}
\begin{equation}\label{eq:cab}
 F(X,Y)=Y^a+\eta X^b+\sum_{ai+bj<ab}\eta_{ij}X^iY^j\in\F[X,Y],\qquad\eta\ne0.
\end{equation}
Nonsingularity of the curve is not needed. Give $X^iY^j$ the \emph{weight} $w(X^iY^j)=ai+bj$, and let $\prec_w$ be the monomial ordering with $M\prec_wM'$ if $w(M)<w(M')$, or $w(M)=w(M')$ and $M$ has the smaller $Y$-exponent. Leading monomials are taken with respect to $\prec_w$; thus $Y^a$ is the leading monomial of $F$. The weights of the monomials with $j<a$ are distinct, and they are the elements of the numerical semigroup $\Lambda=\langle a,b\rangle$:
\begin{equation}\label{eq:unique}
 \text{every element of $\Lambda$ equals $ai+bj$ for unique integers $i\ge0$ and $0\le j<a$.}
\end{equation}
For $x\in\F$ the \emph{fibre} over $x$ consists of the points $(x,y)\in\F^2$ with $F(x,y)=0$. It is \emph{complete} if it has $a$ points. Let $\cA\subseteq\F$ be a set of $s\ge2$ elements with complete fibres and put
\[
 \cX=\{(x,y)\in\F^2:x\in\cA,\ F(x,y)=0\},\qquad N=\#\cX=sa,\qquad P_\cA(X)=\prod_{x\in\cA}(X-x).
\]
The set $\cA$ need not contain every $x$ with a complete fibre. The \emph{footprint} of an ideal $I\subseteq\F[X,Y]$ with respect to $\prec_w$ is the set $\Delta_{\prec_w}(I)$ of the monomials that are not the leading monomial of any polynomial in $I$ \cite{GH2000}. Its elements form a basis of $\F[X,Y]/I$. For a set of points we mean the footprint of its vanishing ideal. The box
\[
 \cE=\{X^iY^j:0\le i<s,\ 0\le j<a\}
\]
will be the footprint $\Delta_{\prec_w}(I(\cX))$ of $\cX$, and $\ev(G)=(G(P))_{P\in\cX}\in\F^N$ denotes evaluation.

\emph{Line subsets.} We include the case $a=1$ with $F=Y-X$ and $b=1$. Then $\cX=\{(x,x):x\in\cA\}$ is a copy of the subset $\cA$ of the affine line, $\cE=\{1,X,\ldots,X^{s-1}\}$, $w(X^i)=i$, and everything below specialises to univariate polynomials evaluated on $\cA$. We call this case a \emph{line subset} and identify $\cX$ with $\cA$.

\begin{lemma}\label{lem:footprint}\leavevmode
\begin{enumerate}
\item[\textup{(i)}] The polynomials $F$ and $P_\cA$ form a Gr\"obner basis of the vanishing ideal $I(\cX)$, $\Delta_{\prec_w}(I(\cX))=\cE$, and $\ev$ maps $\Span(\cE)$ bijectively onto $\F^N$.
\item[\textup{(ii)}] Reducing a polynomial modulo $F$ and $P_\cA$ never increases the weights of its monomials.
\item[\textup{(iii)}] Let $G,G'$ be polynomials whose monomials have $Y$-degree less than $a$, with leading monomials of weights $\mu$ and $\mu'$. After reduction modulo $F$ the product $GG'$ has leading monomial of weight $\mu+\mu'$.
\end{enumerate}
\end{lemma}
\begin{proof}
(i) The leading monomials $Y^a$ and $X^s$ are coprime, so $F$ and $P_\cA$ form a Gr\"obner basis of the ideal they generate, and the quotient by this ideal has basis $\cE$ and dimension $N$. Both polynomials vanish on $\cX$, and every function on $\cX$ is a polynomial function. Hence the ideal is $I(\cX)$ and $\ev$ is bijective on $\Span(\cE)$. (ii) A reduction step replaces $Y^a$ by $-\eta X^b-\sum\eta_{ij}X^iY^j$, of weight $ab=w(Y^a)$, or $X^s$ by smaller powers of $X$. (iii) The product of the leading monomials is some $X^iY^j$ of weight $\mu+\mu'$ with $j\le2a-2$. If $j\ge a$, one reduction step replaces it by $-\eta X^{i+b}Y^{j-a}$ plus terms of smaller weight. So the reduced product contains the monomial of weight $\mu+\mu'$ from \eqref{eq:unique} with a nonzero coefficient, and by (ii) all its other monomials have smaller weight.
\end{proof}

The \emph{normal form} of a polynomial is the polynomial supported on $\cE$ with the same evaluation. Enumerate $\cE=\{M_0,\ldots,M_{N-1}\}$ increasingly with respect to $\prec_w$ and put
\[
 C_k=C_k(\cX)=\Span\{\ev(M_j):0\le j<k\}\subseteq\F^N\qquad(0\le k\le N),
\]
a code of dimension $k$. For a line subset $C_k=\RS_k(\cA)$ is the Reed--Solomon code of the polynomials of degree less than $k$. For $G\ne0$ supported on $\cE$ let $\lm(G)$ be its monomial of largest weight.

\subsection{An order bound and when it is attained}
For $M\in\cE$ let
\[
 \sigma(M)=\#\{M'\in\cE:w(M')-w(M)\in\Lambda\}.
\]
\begin{proposition}[Order bound]\label{prop:order}
Let $G\ne0$ be supported on $\cE$ with $\lm(G)=M=X^iY^j$. Then
\begin{equation}\label{eq:order}
 \wt(\ev(G))\ \ge\ \sigma(M)=\max\{N-w(M),\ (s-i)(a-j)\}.
\end{equation}
Moreover $\sigma(M)=N-w(M)$ if and only if $j=0$ or $i\le s-b$.
\end{proposition}
\begin{proof}
Let $M'\in\cE$ with $w(M')=w(M)+\mu$, $\mu\in\Lambda$, and let $R$ be the monomial of weight $\mu$ and $Y$-degree less than $a$. By Lemma~\ref{lem:footprint}(iii) the product $GR$, reduced modulo $F$, has leading monomial of weight $w(M')$, which by \eqref{eq:unique} is $M'$. Reduction modulo $P_\cA$ does not touch $M'\in\cE$ and creates only monomials of smaller weight. So the normal form of $GR$ has leading monomial $M'$. The $\sigma(M)$ normal forms obtained in this way have distinct leading monomials, so their evaluations are linearly independent, and they vanish wherever $G$ does. Hence $\ev(G)$ has at least $\sigma(M)$ nonzero entries.

For the formula, write $w(X^{i'}Y^{j'})-w(M)=a(i'-i)+b(j'-j)=a(i'-i-b)+b(a+j'-j)$. By \eqref{eq:unique} this lies in $\Lambda$ if and only if $i'\ge i$ in case $j'\ge j$, and if and only if $i'\ge i+b$ in case $j'<j$ \cite[Lemma 23]{CGLMSJ2026}. Counting in the box gives $\sigma(M)=(s-i)(a-j)+j\max\{0,s-i-b\}$. This equals the maximum in \eqref{eq:order}, and the last assertion holds, because $N-w(M)-(s-i)(a-j)=j(s-i-b)$.
\end{proof}

The number $\sigma(M)$ is the Feng--Rao or order bound for primary codes \cite{AG2008,GMMRL2014,CGLMSJ2026}. Its first term $N-w(M)$ is the usual weighted degree bound which coincides with the Goppa bound when the $C_{ab}$ curve is nonsingular. Its second term counts the multiples of $M$ in the box. For norm-trace curves the bound appears in \cite{Geil2003,CLMS2025}.

\begin{theorem}[The bound is attained]\label{thm:sharp}
Suppose that the variables in \eqref{eq:cab} separate, that is, $F(X,Y)=V(Y)-U(X)$ with $V\in\F[Y]$ of degree $a$ and $U\in\F[X]$ of degree $b$, and that some $c\in\F$ has exactly $b$ preimages under $U$ in $\cA$. Then for each $M\in\cE$ there is a polynomial $W_M$ with $\lm(W_M)=M$, all of whose monomials divide $M$, such that $\wt(\ev(W_M))=\sigma(M)$. Consequently
\begin{equation}\label{eq:band}
 d(C_k\setminus C_{k'})=\min\{\sigma(M_j):k'\le j<k\}\qquad(0\le k'<k\le N),
\end{equation}
and in particular $d(C_k)=\min\{\sigma(M_j):j<k\}$.
\end{theorem}
\begin{proof}
Let $\cA_c$ be the set of the $b$ elements $x\in\cA$ with $U(x)=c$. Their fibres have the same second coordinates, the $a$ roots of $V(Y)-c$. Let $M=X^iY^j$, choose a set $\mathcal B$ of $j$ of these roots and a set $\mathcal D\subseteq\cA$ of $i$ elements, and put
\[
 W_M=\prod_{x\in\mathcal D}(X-x)\prod_{y\in\mathcal B}(Y-y).
\]
A point $(x,y)\in\cX$ with $y\in\mathcal B$ has $U(x)=V(y)=c$, so $x\in\cA_c$. Thus the second product vanishes at exactly $j$ points of each fibre over $\cA_c$ and nowhere else on $\cX$. Choose $\mathcal D$ with as few elements of $\cA_c$ as possible. Then $\min\{b,s-i\}$ of the $s-i$ fibres not over $\mathcal D$ lie over $\cA_c$, and $W_M$ is nonzero at $a-j$ points of each of these and at all points of the others. So its weight is $a(s-i)-j\min\{b,s-i\}=\max\{N-w(M),\,(s-i)(a-j)\}$, which is $\sigma(M)$ by Proposition~\ref{prop:order}. Finally, the words of $C_k\setminus C_{k'}$ are the evaluations of the polynomials supported on $\cE$ with leading monomial $M_j$, $k'\le j<k$. So \eqref{eq:band} follows from Proposition~\ref{prop:order} and the words $\ev(W_{M_j})$.
\end{proof}
This is Geil's argument for norm-trace curves \cite{Geil2003}. For a line subset the hypothesis holds trivially and \eqref{eq:band} gives the distances of Reed--Solomon codes.

\begin{example}\label{ex:H2}
The Hermitian curve $Y^2+Y=X^3$ over $\F_4$ has $N=8$ affine points, $a=2$, $b=3$, $s=4$. Its footprint monomials in increasing weight are
\begin{center}
\begin{tabular}{@{}c*{8}{c}@{}}
\toprule
$j$ &0&1&2&3&4&5&6&7\\
$M_j$ &$1$&$X$&$Y$&$X^2$&$XY$&$X^3$&$X^2Y$&$X^3Y$\\
$w(M_j)$&0&2&3&4&5&6&7&9\\
$8-w(M_j)$&8&6&5&4&3&2&1&$-1$\\
multiples in the box&8&6&4&4&3&2&2&1\\
$\sigma(M_j)$&8&6&5&4&3&2&2&1\\
\bottomrule
\end{tabular}
\end{center}
At $M=Y$ the weighted degree bound is better; at $M=X^2Y$ the count of multiples is. Since $\sigma(M_5)=\sigma(M_6)$, the bound is not strictly decreasing.
\end{example}

\subsection{Extended norm-trace point sets}
\begin{proposition}\label{prop:ent}
Let $t$ be a prime power, $e\ge2$, $u$ a positive divisor of $(t^e-1)/(t-1)$, and $\Tr(Y)=Y+Y^t+\cdots+Y^{t^{e-1}}$. Over $\F=\F_{t^e}$ the affine points of the extended norm-trace curve $\Tr(Y)=X^u$ form a point set
\[
 \cX_{t,e,u}=\{(x,y)\in\F^2:\Tr(y)=x^u\}
\]
as in Section~\ref{sec:setting}, with
\[
 a=t^{e-1},\quad b=u,\quad\cA=\{0\}\cup\{x:x^{u(t-1)}=1\},\quad s=u(t-1)+1,\quad N=as .
\]
Every $c\in\F_t^\times$ has exactly $u$ preimages under $x\mapsto x^u$ in $\cA$. Hence Theorem~\ref{thm:sharp} applies, and the values $\sigma(X^iY^j)=\max\{N-ai-uj,\ (s-i)(a-j)\}$ are attained.
\end{proposition}
\begin{proof}
The trace maps $\F$ onto $\F_t$ with fibres of size $a$, so the fibre over $x$ is complete if $x^u\in\F_t$ and empty otherwise. As $u(t-1)$ divides $t^e-1$, the equation $x^{u(t-1)}=1$ has $u(t-1)$ solutions. They are the nonzero $x$ with $x^u\in\F_t$, and $x\mapsto x^u$ maps them onto $\F_t^\times$ with fibres of size $u$. Finally $a$ and $u$ are coprime because $u$ divides $1+t+\cdots+t^{e-1}$.
\end{proof}
Extended norm-trace curves were introduced in \cite{BO2007}. For $\cX_{t,e,u}$ the minimum distances of codes from decreasing monomial sets are determined in \cite[Theorem 4.3]{CLM2024} and \cite[Theorem 3.2]{CLMS2025}, and the relative distances of nested pairs in which every monomial of the difference exceeds those of the smaller set in \cite[Theorem 5.2]{CLMS2025}; this contains \eqref{eq:band} for these point sets. The case $u=(t^e-1)/(t-1)$ is the norm-trace point set $\cN_{t,e}$, with $s=t^e$ and $N=t^{2e-1}$. For $e=2$ it is the Hermitian point set $H_t=\cX_{t,2,t+1}$ of the curve $Y^t+Y=X^{t+1}$ over $\F_{t^2}$, with $t^3$ points. The word \emph{Hermitian} thus occurs in two senses in this paper; we always attach it to the noun, writing Hermitian curve or Hermitian point set for $H_t$, and Hermitian construction or Hermitian dual for Proposition~\ref{prop:constructions}\textup{(b)}. We also use the trace kernel
\[
 T_{t,e}=\{y\in\F_{t^e}:\Tr(y)=0\},\qquad T_t=T_{t,2},
\]
a line subset with $t^{e-1}$ elements. Every other fibre of the trace gives the same code parameters.

\subsection{The central property}
On a line $\sigma(X^i)=s-i$ decreases strictly. On a curve $\sigma$ can increase with the weight: on $H_3$ the monomials $X^8$ and $X^7Y$ have weights $24$ and $25$ and $\sigma=3$ and $4$. But the following holds.
\begin{proposition}[Central property]\label{prop:central}
Let $\cX$ be a point set as in Section~\ref{sec:setting}, with footprint monomials $M_0,\ldots,M_{N-1}$ and codes $C_k=C_k(\cX)$. Assume one of the following:
\begin{enumerate}
\item[\textup{(i)}] $s\ge2b-1$;
\item[\textup{(ii)}] $\cX=\cX_{2,e,u}$ is an extended norm-trace point set of Proposition~\ref{prop:ent}.
\end{enumerate}
Then for every integer $k$ with $N/2<k<N$
\begin{equation}\label{eq:central}
 \min_{N-k\le j<k}\sigma(M_j)=\min_{j<k}\sigma(M_j)<\min_{j<N-k}\sigma(M_j).
\end{equation}
If in addition the hypothesis of Theorem~\ref{thm:sharp} holds, then $d(C_k\setminus C_{N-k})=d(C_k)<d(C_{N-k})$.
\end{proposition}
\begin{proof}
Let $T=X^{s-1}Y^{a-1}$ be the monomial of largest weight. The reflection $M\mapsto T/M$ changes the weight $w$ into $w(T)-w$, so it maps $M_j$ to $M_{N-1-j}$. Call $M_j$ \emph{central} if $j=\lfloor(N-1)/2\rfloor$ or $j=\lceil(N-1)/2\rceil$. Central monomials have index in $[N-k,k-1]$, and the reflection permutes them.

We claim that some central monomial $M_c$ has $X$-exponent at most $s-b$. Then $\sigma(M_c)=N-w(M_c)$ by Proposition~\ref{prop:order}, and every $M_{j'}$ with $j'<N-k$ has smaller weight than $M_c$, so that $\sigma(M_{j'})\ge N-w(M_{j'})>\sigma(M_c)$. This proves \eqref{eq:central}, and the last assertion follows from \eqref{eq:band}.

If $s\ge2b-1$, the $X$-exponents of a central monomial and its reflection add up to $s-1$, so one of them is at most $(s-1)/2\le s-b$. If $\cX=\cX_{2,e,u}$, then $s=u+1$, $a=2^{e-1}$, and $u$ divides $2a-1$; let $m=(2a-1)/u$, an odd integer with $1\le m\le2a-1$. The monomial $M_c=XY^{a-(m+1)/2}$ lies in $\cE$ and has weight $au-(u-1)/2=(w(T)+1)/2$, since $w(T)=2au-u$. As weights are integers, $M_c$ is the upper of the two central monomials, and its $X$-exponent is $1=s-u$.
\end{proof}
Every line subset satisfies (i), and so does $\cX_{t,e,u}$ for $t\ge3$, because then $s=u(t-1)+1\ge2u-1$. Hence the proposition covers all extended norm-trace point sets, and (ii) is needed only for $t=2$. The pairs $C_{N-k}\subset C_k$ are of the kind treated in \cite[Theorem 5.2]{CLMS2025}; the inequality $d(C_k)<d(C_{N-k})$, on which our statements on impurity and minimum locality rest, is not considered there. For small $s$ the inequality \eqref{eq:central} can fail, for instance for three fibres of the Hermitian curve over $\F_9$.

\subsection{Duality}
Let $T=X^{s-1}Y^{a-1}$. By the reflection in the previous proof,
\begin{equation}\label{eq:reflect}
 w(M_j)+w(M_{N-1-j})=w(T)\qquad(0\le j<N).
\end{equation}
For a polynomial $G$ let $\topc(G)$ be the coefficient of $T$ in the normal form of $G$. For $P=(x,y)\in\cX$ put
\begin{equation}\label{eq:lambda}
 \lambda(P)=\frac{1}{P_\cA'(x)\,F_Y(x,y)},
\end{equation}
where $P_\cA'$ and $F_Y$ are the derivatives with respect to $X$ and $Y$. Both factors are nonzero because $x$ is a simple root of $P_\cA$ and $y$ a simple root of $F(x,Y)$. So $\vlam=(\lambda(P))_{P\in\cX}$ is a multiplier.

\begin{lemma}\label{lem:top}
For every polynomial $G$ we have $\topc(G)=\sum_{P\in\cX}\lambda(P)\,G(P)$.
\end{lemma}
\begin{proof}
For $P=(x,y)\in\cX$ the polynomial
\[
 E_P=\frac{P_\cA(X)}{(X-x)P_\cA'(x)}\cdot\frac{F(x,Y)}{(Y-y)F_Y(x,y)}
\]
is supported on $\cE$, takes the value $1$ at $P$ and $0$ at the other points of $\cX$, and has coefficient $\lambda(P)$ at $T$. The normal form of $G$ is $\sum_PG(P)E_P$.
\end{proof}

\begin{proposition}[Duality]\label{prop:flagdual}
$C_k^\perp=\vlam\,C_{N-k}$ for $0\le k\le N$.
\end{proposition}
\begin{proof}
Let $0<k<N$, $j<k$ and $j'<N-k$. By \eqref{eq:reflect} and since weights are distinct,
\[
 w(M_jM_{j'})\le w(M_{k-1})+w(M_{N-k-1})<w(M_{k-1})+w(M_{N-k})=w(T).
\]
By Lemma~\ref{lem:footprint}(ii) the monomial $T$ does not occur in the normal form of $M_jM_{j'}$. Lemma~\ref{lem:top} gives $\ev(M_j)\cdot\vlam\ev(M_{j'})=\topc(M_jM_{j'})=0$. So $\vlam C_{N-k}\subseteq C_k^\perp$, and the dimensions agree. The cases $k=0$ and $k=N$ are trivial.
\end{proof}
For the extended norm-trace point sets the proposition is contained in \cite[Theorem 5.1]{CLM2024}, see also \cite[Theorem 5.3]{CLMS2025}. Lemma~\ref{lem:top} is the mechanism behind the duality theorem for evaluation codes of \cite{LSV2021}. In the language of \cite{GMRT2011,BDH2020}, the codes $C_k$ form an isometry-dual flag. Duality for all decreasing monomial sets is the subject of Section~\ref{sec:dualdec}.

\begin{example}[Multipliers]\label{ex:multipliers}\leavevmode
\begin{enumerate}
\item[\textup{(a)}] For a line subset $\lambda(x)=1/P_\cA'(x)$. For $\cA=\F$ this is the constant $-1$. For a trace kernel $T_{t,e}$ the vanishing polynomial is $\Tr(Y)$, so $\vlam=\vone$. For the set of roots of $X^m-X$, where $m-1$ divides $\#\F-1$, we get $\lambda(0)=-1$ and $\lambda(x)=(m-1)^{-1}$ for $x\ne0$; this is constant if and only if the characteristic $p$ divides $m$.
\item[\textup{(b)}] For $\cX_{t,e,u}$ we have $F_Y=1$ and $P_\cA=X^s-X$, so $\lambda(0,y)=-1$ and $\lambda(x,y)=-u^{-1}$ for $x\ne0$, because $s-1=u(t-1)\equiv-u$ modulo $p$. The entries lie in the prime field, and $\vlam$ is constant if and only if $u\equiv1\pmod p$. This holds for norm-trace and Hermitian point sets, where $\vlam=-\vone$.
\end{enumerate}
\end{example}

\subsection{Duality for every decreasing set}\label{sec:dualdec}
Let $\cX$ be a point set as in Section~\ref{sec:setting}, with box $\cE$, top monomial $T=X^{s-1}Y^{a-1}$, multiplier $\vlam$ from \eqref{eq:lambda} and the functional $\topc$ of Lemma~\ref{lem:top}, so that $\ev(M)\cdot\vlam\ev(M')=\topc(MM')$. A set $L\subseteq\cE$ is \emph{decreasing} if it contains all divisors of its elements. Put $M^*=T/M$ for $M\in\cE$ and
\[
 L^\perp=\cE\setminus\{M^*:M\in L\},\qquad C(L)=\Span\{\ev(M):M\in L\}.
\]
If $L$ is decreasing, so is $L^\perp$; it has $N-\#L$ elements, and $(L^\perp)^\perp=L$. For the initial segment $L=\{M_0,\ldots,M_{k-1}\}$ we get $L^\perp=\{M_0,\ldots,M_{N-k-1}\}$ by \eqref{eq:reflect}, and Proposition~\ref{prop:flagdual} says that $C(L)^\perp=\vlam C(L^\perp)$. For other decreasing sets this can fail.

\begin{proposition}\label{prop:refl}
The following are equivalent.
\begin{enumerate}
\item[\textup{(i)}] $C(L)^\perp=\vlam\,C(L^\perp)$ for every decreasing set $L\subseteq\cE$.
\item[\textup{(ii)}] $\topc(MM')=0$ for all $M,M'\in\cE$ such that $T$ does not divide $MM'$.
\end{enumerate}
Moreover, if $C(L)^\perp=\vmu\,C(L^\perp)$ for every decreasing $L$ and some multiplier $\vmu$, then $\vmu$ is a constant multiple of $\vlam$.
\end{proposition}
\begin{proof}
Assume (ii) and let $M\in L$, $M'\in L^\perp$. Then $(M')^*\notin L$, so $(M')^*$ does not divide $M$, that is, $T\nmid MM'$. Hence $\ev(M)\cdot\vlam\ev(M')=0$, and (i) follows since $\#L+\#L^\perp=N$. Assume (i) and let $T\nmid MM'$. Let $L$ be the set of divisors of $M$. Then $(M')^*\notin L$, so $M'\in L^\perp$ and $\topc(MM')=\ev(M)\cdot\vlam\ev(M')=0$. For the last statement take $L=\cE\setminus\{T\}$, so that $L^\perp=\{1\}$. By Proposition~\ref{prop:flagdual} the dual of $C(L)=C_{N-1}$ is spanned by $\vlam$, and under the hypothesis it is also spanned by $\vmu$.
\end{proof}

\begin{theorem}[Duality criterion]\label{thm:dualdec}
Write $F=Y^a+\sum_{j=0}^{a-1}F_j(X)Y^j$. There is a multiplier $\vmu$ with $C(L)^\perp=\vmu\,C(L^\perp)$ for every decreasing set $L\subseteq\cE$ if and only if $F_1,\ldots,F_{a-1}$ are constant on $\cA$. In that case one can take $\vmu=\vlam$. If $b\le s$, the condition means that $F_1,\ldots,F_{a-1}$ are constant polynomials.
\end{theorem}
\begin{proof}
To compute $\topc(X^uY^e)$, first reduce $Y^e$ modulo $F$, regarded as a monic polynomial in $Y$ over $\F[X]$, and let $S_e(X)$ be the coefficient of $Y^{a-1}$ in the remainder. Then $\topc(X^uY^e)$ is the coefficient of $X^{s-1}$ in the remainder of $X^uS_e(X)$ modulo $P_\cA$. We have $S_e=0$ for $e<a-1$ and $S_{a-1}=1$. Multiplying $Y^a=-\sum_jF_jY^j$ by $Y^{v-1}$ gives, for $1\le v\le a-1$,
\begin{equation}\label{eq:rec}
 S_{a-1+v}=-F_{a-v}-\sum_{h=1}^{v-1}F_{a-h}\,S_{a-1+v-h}.
\end{equation}
The coefficient $F_0$ does not occur. A product $X^uY^e$ of two monomials of $\cE$ is not divisible by $T$ if and only if $e<a-1$ or $u<s-1$. For a polynomial $G$, the coefficient of $X^{s-1}$ in the remainder of $X^uG$ modulo $P_\cA$ vanishes for all $0\le u<s-1$ if and only if $G$ is constant modulo $P_\cA$: if the remainder of $G$ has degree $h\ge1$, take $u=s-1-h$. Hence condition (ii) of Proposition~\ref{prop:refl} holds if and only if $S_a,\ldots,S_{2a-2}$ are constant modulo $P_\cA$, and by \eqref{eq:rec} this holds if and only if $F_{a-1},F_{a-2},\ldots,F_1$ are constant modulo $P_\cA$, that is, constant on $\cA$. By Proposition~\ref{prop:refl} this proves the first two assertions, because a multiplier $\vmu$ as in the theorem is a constant multiple of $\vlam$. Finally $\deg F_j<b$ for $j\ge1$ by \eqref{eq:cab}, so for $b\le s$ a polynomial $F_j$ that is constant on $\cA$ is constant.
\end{proof}

\begin{corollary}\label{cor:separated}
If $F=V(Y)-U(X)$, in particular for every extended norm-trace point set $\cX_{t,e,u}$, then $C(L)^\perp=\vlam\,C(L^\perp)$ for every decreasing set $L\subseteq\cE$.
\end{corollary}
For extended norm-trace curves this is the theorem of Carvalho, L\'opez and Matthews \cite[Theorem 5.1]{CLM2024}, see also \cite[Theorem 5.3]{CLMS2025}, with the multiplier of Example~\ref{ex:multipliers}(b). For norm-trace curves, where $\vlam$ is constant, it goes back to \cite{Geil2003,BO2008}.

\subsection{Frobenius images}
The Hermitian construction requires \eqref{eq:frob}. The following lemma gives a sufficient condition and settles two cases; in general see Remark~\ref{rem:mlfrob}(iii).
\begin{lemma}\label{lem:frob}
Let $\F=\F_{q^2}$.
\begin{enumerate}
\item[\textup{(i)}] If $1\le k'\le k\le N$ and $q\,w(M_{k'-1})\le w(M_{k-1})$, then $C_{k'}^{(q)}\subseteq C_k$.
\item[\textup{(ii)}] Let $\cY$ be a line subset on which $y^q=\alpha y+\beta$ for fixed $\alpha,\beta\in\F$. Then $\RS_k(\cY)^{(q)}=\RS_k(\cY)$ for all $k$. This applies to subsets of $\gamma\F_q$, where $y^q=\gamma^{q-1}y$, and to the fibres of the trace of $\F_{q^2}/\F_q$, where $y^q=c-y$; in particular to $T_q$.
\item[\textup{(iii)}] Let $1<u\mid q+1$. On $\cX_{q,2,u}$ the only code $C_k$ with $1\le k<N/2$ and $C_k^{(q)}=C_k$ is the code $C_1$ of constant words.
\end{enumerate}
\end{lemma}
\begin{proof}
\leavevmode\par
(i) For $j<k'$ we have $\ev(M_j)^{(q)}=\ev(M_j^q)$, and $M_j^q$ has weight at most $w(M_{k-1})$. By Lemma~\ref{lem:footprint}(ii) its normal form is supported on $M_0,\ldots,M_{k-1}$.

(ii) We have $\ev(Y^j)^{(q)}=\ev\bigl((\alpha Y+\beta)^j\bigr)$, and the polynomial $(\alpha Y+\beta)^j$ has degree at most $j$.

(iii) Here $a=q$, $b=u$, $s=u(q-1)+1$ and $w(T)=u(q^2-1)$. Let $C_k^{(q)}=C_k$ with $2\le k<N/2$. By \eqref{eq:reflect} the monomials $M_0,\ldots,M_{k-1}$ have weight less than $w(T)/2$. They form a set that contains all divisors of its elements, so $X$ or $Y$ is among them. If $Y$ is, then $\ev(Y)^{(q)}=\ev(X^u-Y)$, and $X^u-Y$ is a normal form; so $X^u$ and hence $X$ is among them. Now $\ev(X)^{(q)}=\ev(X^q)$ and $q\le s-1$, so $X^q$ is among them, and so is $X^c$ with $c=\lceil u/2\rceil\le q$. If $q\ge3$, then $qc\le s-1$, so $X^{qc}$ is a normal form and must be among them; but its weight $q^2c\ge q^2u/2$ exceeds $w(T)/2$. If $q=2$, then $u=3$ and $k\le3$, whereas $X^2=M_3$ by Example~\ref{ex:H2}.
\end{proof}

\section{The quantum codes}\label{sec:codes}
\subsection{The main theorem}
\begin{definition}\label{def:admissible}
A point set $\cX$ as in Section~\ref{sec:setting} is \emph{admissible} if the variables in \eqref{eq:cab} separate, $F=V(Y)-U(X)$, and some $c\in\F$ has exactly $b$ preimages under $U$ in $\cA$, and if moreover $s\ge2b-1$ or $\cX=\cX_{2,e,u}$.
\end{definition}
Every line subset and every extended norm-trace point set is admissible. Let $\cX$ be admissible with $N$ points. The proof of Proposition~\ref{prop:central} provides a central monomial $M_c$, where $c$ is $\lfloor(N-1)/2\rfloor$ or $\lceil(N-1)/2\rceil$, with $\sigma(M_c)=N-w(M_c)$, so that $\sigma(M_j)\ge N-w(M_j)>\sigma(M_c)$ for all $j<c$. For integers $0\le k'<N/2<k\le N$ we have $k'\le c<k$, and \eqref{eq:band} gives
\begin{equation}\label{eq:dk}
 d(C_k\setminus C_{k'})=d(C_k)=\min_{j<k}\sigma(M_j),\qquad d(C_k)<d(C_{k'})\ \text{ if }k'\ge1,
\end{equation}
with $\sigma$ from \eqref{eq:order}. In particular $d(C_k\setminus C_{N-k})=d(C_k)<d(C_{N-k})$ for $N/2<k<N$. For a line subset $d(C_k)=N-k+1$ and $d(C_{N-k})=k+1$. If $N$ is odd, the central monomial is fixed by the reflection and has weight $w(T)/2$, where $w(T)=N-1+(a-1)(b-1)$, so that
\begin{equation}\label{eq:oddN}
 d(C_{(N+1)/2})=N-\tfrac12w(T)=\tfrac12\bigl(N+1-(a-1)(b-1)\bigr).
\end{equation}

\begin{theorem}[Main theorem]\label{thm:main}
Let $\cX_1$ and $\cX_2$ be admissible point sets over $\F$ with $n_1$ and $n_2$ points and with multipliers $\vlam_1,\vlam_2$ from \eqref{eq:lambda}. Choose integers $n_i/2<k_i<n_i$ and put
\[
 A=C_{k_1}(\cX_1),\quad A_-=C_{n_1-k_1}(\cX_1),\quad B=C_{k_2}(\cX_2),\quad B_-=C_{n_2-k_2}(\cX_2),
\]
\[
 d_i=d(C_{k_i}(\cX_i)),\qquad d_i^-=d(C_{n_i-k_i}(\cX_i))\qquad(i=1,2).
\]
\begin{enumerate}
\item[\textup{(a)}] If $\F=\F_q$, the Euclidean construction of Theorem~\ref{thm:quantum}\textup{(a)} gives a quantum code with parameters
\begin{equation}\label{eq:mainparam}
 \Q{n_1n_2,\ (2k_1-n_1)(2k_2-n_2),\ d_1d_2}_q .
\end{equation}
\item[\textup{(b)}] If $\F=\F_{q^2}$, all entries of $\vlam_i^{q-1}$ are equal for $i=1,2$, and $A_-^{(q)}\subseteq A$ and $B_-^{(q)}=B_-$, then the Hermitian construction of Theorem~\ref{thm:quantum}\textup{(b)} gives a quantum code with the parameters \eqref{eq:mainparam} over the alphabet of size $q$.
\end{enumerate}
In both cases:
\begin{enumerate}
\item[\textup{(c)}] Every row $\{P\}\times\cX_2$ is a recovery set for $d_2-1$ erasures, and the code has locality $(n_2-d_2+1,\,d_2)$.
\item[\textup{(d)}] The smallest weight of a nonzero check is $s_*=\min\{d_2^-,\,d_1^-d_2\}$, and the code is impure if and only if $d_2^-<d_1d_2$.
\item[\textup{(e)}] If $\cX_2$ is a line subset and either $k_2+1\le d_1^-(n_2-k_2+1)$ or the code is impure, then $\rmin(\delta)=k_2$ for every $2\le\delta\le n_2-k_2+1$.
\end{enumerate}
\end{theorem}
\begin{proof}
By Proposition~\ref{prop:flagdual}, $A^\perp=\vlam_1A_-$ and $B^\perp=\vlam_2B_-$. By \eqref{eq:dk}, $d(A\setminus A_-)=d_1<d_1^-$ and $d(B\setminus B_-)=d_2<d_2^-$. Now (a) and (b) are Theorem~\ref{thm:quantum}, and (d) is \eqref{eq:sstar} together with $d_1^-d_2>d_1d_2$. For (c) note that $d_2\ge2$, because $B^\perp=\vlam_2B_-$ contains the word $\vlam_2$ of full support, and apply Proposition~\ref{prop:rows}. For (e) apply Theorem~\ref{thm:minloc}; when $\cX_2$ is a line subset and the code is impure, we have $k_2+1=d_2^-<d_1d_2<d_1^-d_2$.
\end{proof}

\begin{remark}[Using the theorem]\label{rem:choices}\leavevmode
\begin{enumerate}
\item[\textup{(i)}] The numbers $d_i$ and $d_i^-$ are obtained by minimising \eqref{eq:order} over the first $k_i$, respectively $n_i-k_i$, monomials.
\item[\textup{(ii)}] In (a) a single constituent suffices if $\vlam_1\ot\vlam_2$ is a constant times a square. This holds if the multipliers are constant, in characteristic two, and, for extended norm-trace and trace-kernel factors, if $\F$ has even degree over its prime field (Example~\ref{ex:multipliers}).
\item[\textup{(iii)}] In (b) the condition on the multipliers holds for the point sets of Example~\ref{ex:multipliers}(b) and for trace kernels. By Lemma~\ref{lem:frob} the second factor can be a fibre of the trace or a subset of $\gamma\F_q$, with any $k_2$. If the second factor is $\cX_{q,2,u}$ with $u>1$, only $k_2=n_2-1$ is possible, and then $d_2=2$. For the first factor Lemma~\ref{lem:frob}(i) gives the sufficient condition $q\,w(M_{n_1-k_1-1})\le w(M_{k_1-1})$.
\item[\textup{(iv)}] Theorems~\ref{thm:dist}--\ref{thm:minloc} hold, under their hypotheses, for all nested pairs that are dual up to multipliers. Decreasing monomial sets $L$ with $\emptyset\ne L^\perp\subsetneq L$ on extended norm-trace point sets, and on products of such sets and lines, provide further pairs $C(L^\perp)\subset C(L)$; see Sections~\ref{sec:dualdec}, \ref{sec:product} and~\ref{sec:binary}.
\end{enumerate}
\end{remark}

\begin{example}[A first impure code]\label{ex:first}
Take $\cX_1=\cX_2=H_2$ over $\F_4$ and $k_1=k_2=5$. By Example~\ref{ex:H2}, $A=B=C_5$ is spanned by the evaluations of $1,X,Y,X^2,XY$ and $A_-=B_-=C_3$ by those of $1,X,Y$; moreover $d_i=3$ and $d_i^-=5$. The multipliers are $\vone$. Theorem~\ref{thm:main} gives a single-code CSS code $\Q{64,4,9}_4$ with locality $(6,3)$ and $s_*=5$. Let $\omega^2+\omega+1=0$. On $H_2$ the polynomial $X(Y-\omega)$ is nonzero at three points, so
\[
 X_1(Y_1-\omega)\,X_2(Y_2-\omega)
\]
has weight $9$ and represents a nontrivial logical error. On the other hand $(1-X_1^3)(1-Y_1)$ is the indicator of the point $(0,0)$ and $Y-\omega$ is nonzero at five points, so
\[
 (1-X_1^3)(1-Y_1)(Y_2-\omega)
\]
evaluates to a word of weight $5$ in $\F^{8}\ot B_-\subseteq E(A_-)$, a check.
\end{example}

\subsection{The footprint bound and decreasing sets on a product}\label{sec:product}
The distances in Theorem~\ref{thm:main} were obtained from Theorem~\ref{thm:dist}. They also follow from coset-distance multiplicativity and the one-factor order bounds on the product of the two point sets, which generalises the footprint-bound argument of \cite{GHMM2026b} for grids. This subsection explains the connection. It also gives the dual and the minimum distance of every code defined by a decreasing set of monomials on a product of point sets satisfying the hypothesis of Theorem~\ref{thm:sharp}, which is what Section~\ref{sec:multilevel} needs.

Let $\cX_1\subseteq\F^{m_1}$ and $\cX_2\subseteq\F^{m_2}$ be finite point sets, described in disjoint sets of variables $\bm X$ and $\bm Y$. Fix monomial orderings $\prec_1$ and $\prec_2$, and let $\cE_i$ be the footprint of the vanishing ideal $I(\cX_i)$, that is, the set of monomials that are not leading monomials of elements of $I(\cX_i)$. Evaluation maps $\Span(\cE_i)$ bijectively onto $\F^{\#\cX_i}$. For $M\in\cE_i$ let
\[
 \tau_i(M)=\min\{\wt(\ev(G)):G\text{ supported on }\cE_i,\ \lm(G)=M\}
\]
be the \emph{coset distance} at $M$. In the setting of Section~\ref{sec:onefactor} we have $\sigma\le\tau$ by Proposition~\ref{prop:order}, with equality under the hypothesis of Theorem~\ref{thm:sharp}.

On the product $\cP=\cX_1\times\cX_2$ we use the \emph{block ordering}, which compares second factors first: for monomials $M,R$ in $\bm X$ and $M',R'$ in $\bm Y$,
\[
 MM'\prec RR'\quad\Longleftrightarrow\quad M'\prec_2R'\ \text{ or }\ (M'=R'\text{ and }M\prec_1R).
\]
The union of Gr\"obner bases of $I(\cX_1)$ and $I(\cX_2)$ is a Gr\"obner basis of the ideal they generate, since leading monomials in disjoint sets of variables are coprime. This ideal vanishes on $\cP$, and its footprint $\{MM':M\in\cE_1,M'\in\cE_2\}$ has $\#\cP$ elements, so it is $I(\cP)$. Let $\tau$ be the coset distance on $\cP$.

\begin{proposition}[Coset distances multiply]\label{prop:mult}
$\tau(MM')=\tau_1(M)\,\tau_2(M')$ for all $M\in\cE_1$ and $M'\in\cE_2$.
\end{proposition}
\begin{proof}
Let $G$ be supported on the footprint of $I(\cP)$ with $\lm(G)=MM'$, and write $G=\sum_{R'\preceq_2M'}G_{R'}(\bm X)\,R'(\bm Y)$ with every $G_{R'}$ supported on $\cE_1$. Because the block ordering compares second factors first, $G_{M'}$ has leading monomial $M$. So $G_{M'}(P)\ne0$ for at least $\tau_1(M)$ points $P\in\cX_1$. For each of them the polynomial $G(P,\bm Y)$ is supported on $\cE_2$ and has leading monomial $M'$, so it is nonzero at no fewer than $\tau_2(M')$ points of $\cX_2$. Hence $\wt(\ev(G))\ge\tau_1(M)\tau_2(M')$. Equality holds for $G=G_1(\bm X)G_2(\bm Y)$ with $G_1$ and $G_2$ attaining $\tau_1(M)$ and $\tau_2(M')$.
\end{proof}
In the language of polar codes the numbers $\tau(M)$ are partial distances, and for binary matrices the proposition is \cite[Theorem 12]{LY2014}.

Now let $\cX_1,\ldots,\cX_m$ be point sets as in Section~\ref{sec:setting}, in disjoint pairs of variables, that satisfy the hypothesis of Theorem~\ref{thm:sharp}. Let $\cE_j$, $T_j$, $\vlam_j$ and $\sigma_j$ be the box, the top monomial, the multiplier \eqref{eq:lambda} and the order bound of $\cX_j$. Put $\cP=\cX_1\times\cdots\times\cX_m$, $N=\#\cP$, $T=T_1\cdots T_m$, $\vlam_\cP=\vlam_1\ot\cdots\ot\vlam_m$, let $\cE$ be the set of the products $M=M^{(1)}\cdots M^{(m)}$ with $M^{(j)}\in\cE_j$, and for $M\in\cE$ and $L\subseteq\cE$ let
\begin{gather*}
 \sigma(M)=\prod_{j=1}^m\sigma_j(M^{(j)}),\qquad M^*=T/M,\\
 L^\perp=\cE\setminus\{M^*:M\in L\},\qquad C(L)=\Span\{\ev(M):M\in L\}.
\end{gather*}
As in Section~\ref{sec:dualdec}, $L$ is \emph{decreasing} if it contains all divisors of its elements; then $L^\perp$ is decreasing as well, it has $N-\#L$ elements, and $(L^\perp)^\perp=L$.

\begin{proposition}[Decreasing sets on a product]\label{prop:product}
For every decreasing set $L\subseteq\cE$:
\begin{enumerate}
\item[\textup{(a)}] $C(L)^\perp=\vlam_\cP\,C(L^\perp)$.
\item[\textup{(b)}] $d(C(L))=\min\{\sigma(M):M\in L\}$. For each $M\in\cE$ there is a polynomial $W_M$ that contains $M$, all of whose monomials divide $M$, with $\wt(\ev(W_M))=\sigma(M)$.
\item[\textup{(c)}] For every $t$ the set $\{M\in\cE:\sigma(M)\ge t\}$ is decreasing.
\end{enumerate}
\end{proposition}
\begin{proof}
(a) For $M,M'\in\cE$, Lemma~\ref{lem:top} applied to each factor gives $\ev(M)\cdot\vlam_\cP\ev(M')=\prod_j\topc_j(M^{(j)}M'^{(j)})$. If $M\in L$ and $M'\in L^\perp$, then $(M')^*\notin L$, so $(M')^*$ does not divide $M$. Hence $T_j\nmid M^{(j)}M'^{(j)}$ for some $j$, and $\topc_j(M^{(j)}M'^{(j)})=0$ by Corollary~\ref{cor:separated} and Proposition~\ref{prop:refl}. Moreover $\#L+\#L^\perp=N$. (b) Use the weight orderings on the factors and the block ordering, applied $m-1$ times, on $\cP$. A nonzero word of $C(L)$ is $\ev(G)$ with $G$ supported on $L$. Its leading monomial $M$ lies in $L$, and $\wt(\ev(G))\ge\prod_j\tau_j(M^{(j)})\ge\sigma(M)$ by Propositions~\ref{prop:mult} and~\ref{prop:order}. Conversely, the product $W_M=\prod_jW_{M^{(j)}}$ of the polynomials of Theorem~\ref{thm:sharp} contains $M$, all its monomials divide $M$, and its weight is $\sigma(M)$. (c) If $M$ divides $M'$ in $\cE_j$ and $w(M'')-w(M')$ lies in the semigroup, then so does $w(M'')-w(M)$. Hence $\sigma_j(M)\ge\sigma_j(M')$.
\end{proof}
For $m=1$ part (a) is Corollary~\ref{cor:separated}. On a line with $n$ points we have $\sigma(X^i)=n-i$ and $\sigma((X^i)^*)=i+1$, so on a product of lines $\sigma(M)$ and $\sigma(M^*)$ are the two products that occur in the bounds \cite[(15)]{LLLLimp2026}; they are also the quantities by which the hyperbolic-type codes of \cite{GH2003} and the nested pairs of \cite[Section 3]{GHRG2018} are defined. For products of lines the proposition is known: (b) is the footprint bound for Cartesian codes \cite{GT2013,GHRG2018}, and (a) and (b) are \cite[Theorems 3.3 and 3.9]{CLMS2021}. For one extended norm-trace curve (b) is \cite[Theorem 4.3]{CLM2024}.

\begin{remark}\label{rem:block}
The two-level code $E(A)$ of Theorem~\ref{thm:main} is spanned by the evaluations of the monomials $M_iM_j'$ with $j<n_2-k_2$, or with $i<k_1$ and $j<k_2$, where $M_i$ and $M_j'$ run through $\cE_1$ and $\cE_2$ in weight order. This set is decreasing, and Proposition~\ref{prop:product}(b) gives \eqref{eq:ordinary} for it. For a word of $E(A)\setminus E(A_-)$ the leading monomial $M_iM_j'$ in the block ordering has $n_2-k_2\le j<k_2$ and $i<k_1$. By Proposition~\ref{prop:mult} its weight is at least $d(C_{k_1})\,d(C_{k_2}\setminus C_{n_2-k_2})$. This generalises the footprint-bound argument of \cite[Equations (12)--(14)]{GHMM2026b} for grids, and gives the distance of Theorem~\ref{thm:main} by one application of Proposition~\ref{prop:mult} together with the one-factor order bounds of Section~\ref{sec:onefactor} (whereas on curves merely counting multiples inside the footprint box can be strictly weaker). On a grid the one-factor bounds decrease monotonically. On curves the central property (Proposition~\ref{prop:central}) shows that nothing is lost when $i$ ranges over all indices below $k_1$. The leading monomial need indeed not have $i\ge n_1-k_1$: on $H_2\times H_2$ with $k_1=k_2=5$ the polynomial $X_2Y_2+X_1^2X_2^2$ represents a word outside $E(A_-)$, because of its last term, but its leading monomial is $X_2Y_2$, with first factor $M_0=1$. For other nested pairs the footprint estimates of \cite[Theorem 16]{GHRG2018} can be weaker than Theorem~\ref{thm:dist} for every monomial ordering \cite[Theorem 16]{LLLLimp2026}.
\end{remark}

\subsection{Examples}\label{sec:tables}
Tables~\ref{tab:line}, \ref{tab:whole} and~\ref{tab:herm} list codes of Theorem~\ref{thm:main}. The columns $(d_i,d_i^-)$ contain the distances of $C_{k_i}$ and $C_{n_i-k_i}$, computed from \eqref{eq:order}. An asterisk marks a minimum locality: $r=\rmin(\delta')$ for every $2\le\delta'\le\delta$, by part (e) of the theorem and, for the code $\Q{729,525,6}_3$ of Table~\ref{tab:herm}, by Corollary~\ref{cor:recovery}(iii). The other localities are the row guarantees of part (c). The column $\exc$ is the excess \eqref{eq:exc} over the pure bound for the displayed locality, and $\kpart$ is the bound \eqref{eq:part} for the partition into rows. A dagger marks a pure code; all other codes are impure. Here $\F_8^\times$ is the set of nonzero elements of $\F_8$ and $S_5=\{z\in\F_9:z^5=z\}$.

\begin{table}[htbp]
\centering\footnotesize
\setlength{\tabcolsep}{3.5pt}
\begin{tabular}{@{}lllllrlrr@{}}
\toprule
Point sets & $(k_1,k_2)$ & $(d_1,d_1^-)$ & $(d_2,d_2^-)$ & $\Q{n,k,d}_q$ & $s_*$ & $(r,\delta)$ & $\exc$ & $\kpart$\\
\midrule
$H_{2}\times \F_{4}$ & $(5,3)$ & $(3,5)$ & $(2,4)$ & $\Q{32,4,6}_{4}$ & 4 & $(3,2)^{*}$ & $-4$ & 10\\
$\cN_{2,3}\times \F_8^{\times}$ & $(29,4)$ & $(3,25)$ & $(4,5)$ & $\Q{224,26,12}_{8}$ & 5 & $(4,4)^{*}$ & $5$ & 28\\
$H_{3}\times T_{3}$ & $(14,2)$ & $(11,12)$ & $(2,3)$ & $\Q{81,1,22}_{9}$ & 3 & $(2,2)^{*}$ & $1$ & 7\\
$H_{3}\times S_5$ & $(14,3)$ & $(11,12)$ & $(3,4)$ & $\Q{135,1,33}_{9}$ & 4 & $(3,3)^{*}$ & $9$ & 7\\
$H_{3}\times \F_{9}$ & $(14,5)$ & $(11,12)$ & $(5,6)$ & $\Q{243,1,55}_{9}$ & 6 & $(5,5)^{*}$ & $29$ & 7\\
$\cX_{3,2,2}\times T_{3}$ & $(8,2)$ & $(7,8)$ & $(2,3)$ & $\Q{45,1,14}_{9}$ & 3 & $(2,2)^{*}$ & $2$ & 3\\
$H_{4}\times T_{4}$ & $(33,3)$ & $(26,28)$ & $(2,4)$ & $\Q{256,4,52}_{16}$ & 4 & $(3,2)^{*}$ & $-32$ & 60\\
$H_{4}\times \F_{16}$ & $(33,9)$ & $(26,28)$ & $(8,10)$ & $\Q{1024,4,208}_{16}$ & 10 & $(9,8)^{*}$ & $96$ & 36\\
$H_{5}\times T_{5}$ & $(63,3)$ & $(53,54)$ & $(3,4)$ & $\Q{625,1,159}_{25}$ & 4 & $(3,3)^{*}$ & $54$ & 21\\
$H_{8}\times T_{8}$ & $(257,5)$ & $(228,230)$ & $(4,6)$ & $\Q{4096,4,912}_{64}$ & 6 & $(5,4)^{*}$ & $92$ & 300\\
$\cX_{3,4,2}\times T_{3,4}$ & $(68,14)$ & $(55,56)$ & $(14,15)$ & $\Q{3645,1,770}_{81}$ & 15 & $(14,14)^{*}$ & $637$ & 27\\
\bottomrule
\end{tabular}
\caption{Euclidean construction, Theorem~\ref{thm:main}(a), with a line subset as second factor.}\label{tab:line}
\end{table}

\begin{table}[htbp]
\centering\footnotesize
\setlength{\tabcolsep}{3.5pt}
\begin{tabular}{@{}lllllrlrr@{}}
\toprule
Point sets & $(k_1,k_2)$ & $(d_1,d_1^-)$ & $(d_2,d_2^-)$ & $\Q{n,k,d}_q$ & $s_*$ & $(r,\delta)$ & $\exc$ & $\kpart$\\
\midrule
$H_{2}\times H_{2}$ & $(5,5)$ & $(3,5)$ & $(3,5)$ & $\Q{64,4,9}_{4}$ & 5 & $(6,3)$ & $-12$ & 24\\
$H_{3}\times H_{3}$ & $(14,14)$ & $(11,12)$ & $(11,12)$ & $\Q{729,1,121}_{9}$ & 12 & $(17,11)$ & $-34$ & 109\\
$\cX_{3,2,2}\times \cX_{3,2,2}$ & $(8,8)$ & $(7,8)$ & $(7,8)$ & $\Q{225,1,49}_{9}$ & 8 & $(9,7)$ & $8$ & 21\\
$\cX_{3,2,2}\times \cX_{3,2,2}$ & $(9,8)$ & $(6,9)$ & $(7,8)$ & $\Q{225,3,42}_{9}$ & 8 & $(9,7)$ & $2$ & 23\\
$H_{4}\times H_{4}$ & $(33,33)$ & $(26,28)$ & $(26,28)$ & $\Q{4096,4,676}_{16}$ & 28 & $(39,26)$ & $-71$ & 446\\
$\cX_{2,4,3}\times \cX_{2,4,5}$ & $(17,25)$ & $(9,11)$ & $(10,13)$ & $\Q{1536,4,90}_{16}$ & 13 & $(39,10)$ & $-506$ & 836\\
$H_{5}\times H_{5}$ & $(63,63)$ & $(53,54)$ & $(53,54)$ & $\Q{15625,1,2809}_{25}$ & 54 & $(73,53)$ & $560$ & 1065\\
$\cX_{5,2,2}\times \cX_{5,2,2}$ & $(23,23)$ & $(21,22)$ & $(21,22)$ & $\Q{2025,1,441}_{25}$ & 22 & $(25,21)$ & $228$ & 65\\
$\cX_{5,2,2}\times \cX_{5,2,2}$ & $(32,24)$ & $(12,31)$ & $(20,23)$ & $\Q{2025,57,240}_{25}$ & 23 & $(26,20)$ & $15$ & 217\\
$\cX_{5,2,3}\times \cX_{5,2,2}$ & $(33,23)$ & $(29,30)$ & $(21,22)$ & $\Q{2925,1,609}_{25}$ & 22 & $(25,21)$ & $306$ & 109\\
$\cX_{5,2,3}\times \cX_{5,2,3}$ & $(41,34)$ & $(21,38)$ & $(28,31)$ & $\Q{4225,51,588}_{25}$ & 31 & $(38,28)$ & $12$ & 405\\
$\cX_{7,2,2}\times \cX_{7,2,2}$ & $(66,50)$ & $(23,64)$ & $(39,48)$ & $\Q{8281,369,897}_{49}$ & 48 & $(53,39)$ & $18$ & 865\\
$H_{8}\times H_{8}$ & $(257,257)$ & $(228,230)$ & $(228,230)$ & $\Q{262144,4,51984}_{64}$ & 230 & $(285,228)$ & $25106$ & 8812\\
$\cX_{7,3,3}\times \cX_{7,3,3}$ & $(466,466)$ & $(418,419)$ & $(418,419)$ & $\Q{866761,1,174724}_{343}$ & 419 & $(514,418)$ & $92874$ & 24421\\
\bottomrule
\end{tabular}
\caption{Euclidean construction, Theorem~\ref{thm:main}(a), with whole-curve recovery. The localities are row guarantees.}\label{tab:whole}
\end{table}

\begin{table}[htbp]
\centering\footnotesize
\setlength{\tabcolsep}{3.5pt}
\begin{tabular}{@{}lllllrlrr@{}}
\toprule
Point sets & $(k_1,k_2)$ & $(d_1,d_1^-)$ & $(d_2,d_2^-)$ & $\Q{n,k,d}_q$ & $s_*$ & $(r,\delta)$ & $\exc$ & $\kpart$\\
\midrule
$H_{2}\times \F_{4}$ & $(7,3)$ & $(2,8)$ & $(2,4)$ & $\Q{32,12,4}_{2}^{\dagger}$ & 4 & $(3,2)^{*}$ & $0$ & 12\\
$H_{3}\times T_{3}$ & $(24,2)$ & $(3,23)$ & $(2,3)$ & $\Q{81,21,6}_{3}$ & 3 & $(2,2)^{*}$ & $0$ & 23\\
$H_{3}\times S_5$ & $(24,4)$ & $(3,23)$ & $(2,5)$ & $\Q{135,63,6}_{3}$ & 5 & $(4,2)^{*}$ & $-7$ & 75\\
$H_{3}\times H_{3}$ & $(24,26)$ & $(3,23)$ & $(2,27)$ & $\Q{729,525,6}_{3}^{\dagger}$ & 27 & $(26,2)^{*}$ & $-73$ & 667\\
$\cX_{3,2,2}\times T_{3}$ & $(12,2)$ & $(3,12)$ & $(2,3)$ & $\Q{45,9,6}_{3}$ & 3 & $(2,2)^{*}$ & $0$ & 11\\
$H_{4}\times T_{4}$ & $(58,3)$ & $(4,54)$ & $(2,4)$ & $\Q{256,104,8}_{4}$ & 4 & $(3,2)^{*}$ & $-10$ & 120\\
$\cX_{5,2,2}\times T_{5}$ & $(39,3)$ & $(5,38)$ & $(3,4)$ & $\Q{225,33,15}_{5}$ & 4 & $(3,3)^{*}$ & $2$ & 37\\
$\cX_{5,2,3}\times T_{5}$ & $(58,3)$ & $(5,55)$ & $(3,4)$ & $\Q{325,51,15}_{5}$ & 4 & $(3,3)^{*}$ & $1$ & 57\\
$\cX_{7,2,4}\times T_{7}$ & $(162,4)$ & $(7,154)$ & $(4,5)$ & $\Q{1225,149,28}_{7}$ & 5 & $(4,4)^{*}$ & $2$ & 163\\
$H_{3}\times T_{3}$ & $(26,2)$ & $(2,27)$ & $(2,3)$ & $\Q{81,25,4}_{3}$ & 3 & $(2,2)^{*}$ & $1$ & 25\\
\bottomrule
\end{tabular}
\caption{Hermitian construction, Theorem~\ref{thm:main}(b). The coordinate field is $\F_{q^2}$. A dagger marks a pure code.}\label{tab:herm}
\end{table}

\emph{Comments on Table~\ref{tab:line}.} The second factor is a line subset, so all localities are minimum localities. For $\cN_{2,3}\times\F_8^\times$ the multiplier of the second factor has the entries $\lambda_2(z)=z$, and the multiplier $\vv$ with $v(P,z)=z^4$ gives a single constituent. Here $k=26$ against $\kpart=28$; for the other codes of the table $k/\kpart\le2/5$. For the four rows with $2k_2-n_2=2$, chains give more logical qudits at the same length, distance and locality (Table~\ref{tab:chains}).

\emph{Comments on Table~\ref{tab:whole}.} The recovery sets are whole curves. In the last row $\vlam_1\ot\vlam_2$ takes the values $1,3^{-1},9^{-1}$, and $3$ is not a square in $\F_{343}$, so we use two constituents. In all other rows of Tables~\ref{tab:line} and~\ref{tab:whole} a single constituent suffices: by Remark~\ref{rem:choices}(ii), and on $S_5$ because the entries $\pm1$ of its multiplier are squares in $\F_9$.

\emph{Comments on Table~\ref{tab:herm}.} The second factors satisfy $B_-^{(q)}=B_-$: they are trace kernels, or $B_-$ consists of the constant words. The condition $A_-^{(q)}\subseteq A$ holds by Lemma~\ref{lem:frob}(i) in every row. The codes $\Q{225,33,15}_5$, $\Q{325,51,15}_5$, $\Q{1225,149,28}_7$ and the code of the last row exceed the pure bound, and $\Q{81,21,6}_3$ and $\Q{45,9,6}_3$ meet it with equality although they are impure. For each distance $d_1$ we took the largest $k_1$ with $d(C_{k_1})=d_1$. The codes of this table are much closer to the bound \eqref{eq:part} than those of Tables~\ref{tab:line} and~\ref{tab:whole}: the median of $k/\kpart$ is $89.3\%$ here, against $14.3\%$ and $1.2\%$ there. The last row belongs to the family of impure codes $\Q{u^4,u^3-2,u+1}_u$ with $\rmin(\delta)=(u+1)/2$ for $2\le\delta\le(u+1)/2$, obtained for odd prime powers $u$ on $H_u\times T_u$ with $k_1=u^3-1$ and $k_2=(u+1)/2$; here $A$ is the parity-check code of length $u^3$. The family attains the bound \eqref{eq:part} and exceeds the pure bound by $(u-1)/2$, and its parameters already follow from \cite[Theorem 27]{LLLLimp2026}. For odd square $u$, the same parameters at $r=\delta=(u+1)/2$ also follow from \cite[Theorem 5.9, (5.7)]{ZC2026b} with $q=N=u$ and $t=u^2$. The pure code of the first row attains the bound \eqref{eq:part} as well. All codes in Tables~\ref{tab:line}--\ref{tab:herm} satisfy the bounds of \cite[Theorem 13, (12)--(13), and Corollary 16, (18)]{MS2026}, which require no purity assumption. For $\delta=2$ both expressions agree with \cite[Theorem 35]{GG2023} when the locality parameter in \cite{GG2023} is $r+1$ (see \cite[Remark 14 and the paragraph following (19)]{MS2026}). Chains improve the row $H_4\times T_4$ to $\Q{256,112,8}_4$ (Table~\ref{tab:chains}), and a chain on a flag of $H_3$ improves the pure code $\Q{729,525,6}_3$ to $\Q{729,655,6}_3$ (Remark~\ref{rem:general}).

\subsection{Two infinite families}
\begin{lemma}\label{lem:u2}
Let $t$ be an odd prime power, $e$ an even integer, and $\cX=\cX_{t,e,2}$, so that $a=t^{e-1}$, $s=2t-1$ and $N=as$ is odd. Put $k=(N+1)/2$ and $D=a(t-1)+1$. Then $d(C_k)=D$ and $d(C_{N-k})=D+1$. The multiplier of $\cX$ is a constant times a square.
\end{lemma}
\begin{proof}
The exponent $2$ divides $1+t+\cdots+t^{e-1}$ because $t$ is odd and $e$ even. By \eqref{eq:oddN} with $b=2$ we have $d(C_k)=(N-a+2)/2=D$, and the central monomial $M_{k-1}$ has weight $w(T)/2=at-1$. The monomial $X^{t-2}Y^{a-1}$ has weight $at-2$ and is therefore $M_{k-2}$. Its $X$-exponent is at most $s-2$, so $\sigma(M_{k-2})=N-(at-2)=D+1$ by Proposition~\ref{prop:order}, and the earlier monomials have larger values $\sigma\ge N-w$. Hence $d(C_{N-k})=D+1$. The entries $-1$ and $-2^{-1}$ of the multiplier lie in the prime field, and $\F_{t^e}$ has even degree over it.
\end{proof}

\begin{proposition}[Whole-curve recovery]\label{prop:whole}
Let $t$ be an odd prime power, $N=t(2t-1)$ and $D=t^2-t+1$. The point set $\cX_{t,2,2}\times\cX_{t,2,2}$ over $\F_{t^2}$ with $k_1=k_2=(N+1)/2$ gives an impure single-code CSS code
\[
 \Q{N^2,1,D^2}_{t^2},\qquad(r,\delta)=(t^2,D),\qquad s_*=D+1,
\]
with excess $\exc=t^2(t-2)^2+\bigl((t-2)^2-3\bigr)/2>0$ over the pure bound.
\end{proposition}
\begin{proof}
By Lemma~\ref{lem:u2} with $e=2$ we have $d_i=D$ and $d_i^-=D+1$. Theorem~\ref{thm:main} gives the parameters, the locality $(N-D+1,D)=(t^2,D)$ and $s_*=D+1<D^2$. For the excess, $(n+k)/2=(N^2+1)/2$ and $\lceil(N^2+1)/(2t^2)\rceil=2t^2-2t+1=2D-1$, so $\exc=D^2+2(D-1)^2-(N^2+1)/2$, which is the stated expression in $t$.
\end{proof}

\begin{proposition}[Recovery within a trace fibre]\label{prop:fibre}
Let $t$ be an odd prime power, $e$ an even integer, $a=t^{e-1}$, $N=a(2t-1)$, $D=a(t-1)+1$ and $R=(a+1)/2$. The point set $\cX_{t,e,2}\times T_{t,e}$ over $\F_{t^e}$ with $k_1=(N+1)/2$ and $k_2=R$ gives an impure single-code CSS code
\[
 \Q{aN,1,DR}_{t^e},\qquad\rmin(\delta)=R\ \ (2\le\delta\le R),\qquad s_*=R+1.
\]
Its excess over the pure bound for the locality $(R,R)$ is
\[
 \exc=\tfrac12(a-1)\bigl((t-1)a-2t+h\bigr)>0,\qquad h=\Bigl\lceil\frac{2t}{a+1}\Bigr\rceil .
\]
For $e=2$ this is $\exc=(t-1)^2(t-2)/2$.
\end{proposition}
\begin{proof}
By Lemma~\ref{lem:u2}, $d_1=D$ and $d_1^-=D+1$. The second factor is a line subset with $n_2=a$ points and multiplier $\vone$, so $d_2=R$ and $d_2^-=R+1$. Theorem~\ref{thm:main} gives the parameters, $s_*=\min\{R+1,(D+1)R\}=R+1<DR$, and the minimum locality. For the excess put $n=aN$. Then $(n+1)/(2R)=(2t-1)(a-1)+2t/(a+1)$, so the ceiling in \eqref{eq:exc} is $(2t-1)(a-1)+h$, and a direct computation gives the formula. It is positive because $a\ge t\ge3$ and $h\ge1$ give $(t-1)a-2t+h\ge t(t-3)+1$. For $e=2$ we have $a=t$ and $h=2$.
\end{proof}

For $t=3$ the two families start with $\Q{225,1,49}_9$ and $\Q{45,1,14}_9$; they appear in Tables~\ref{tab:whole} and~\ref{tab:line}. The curve $\cX_{3,4,2}$ over $\F_{81}$ with a trace fibre gives $\Q{3645,1,770}_{81}$ with $\rmin=14$ and excess $637$, whereas whole-curve recovery on $\cX_{3,4,2}\times\cX_{3,4,2}$ gives $\Q{18225,1,3025}_{81}$ with locality $(81,55)$ and excess $-40$. The two choices optimise different parameters. Both families have $k=1$ and a growing alphabet; Tables~\ref{tab:line}--\ref{tab:herm} show that exceeding the pure bound is not confined to $k=1$.

\subsection{A binary family on \texorpdfstring{$H_2\times H_2$}{H2 x H2}}\label{sec:binary}
This subsection illustrates Remark~\ref{rem:choices}(iv): it uses decreasing sets that are not initial segments. It also shows that the parameters $\Q{n,k,d}_q$ do not determine the minimum locality.

Let $\F=\F_4$ and $\cX_1=\cX_2=H_2$, with box $\cE=\{X^iY^j:i<4,\ j<2\}$ and multiplier $\vone$. For a decreasing set $L\subseteq\cE$ we have $C(L)^\perp=C(L^\perp)$ by Corollary~\ref{cor:separated}, and $d(C(L))=\min\{\sigma(M):M\in L\}$ by Proposition~\ref{prop:product}(b), with $\sigma$ from Example~\ref{ex:H2}. We apply the Hermitian construction of Theorem~\ref{thm:quantum}(b), with $q=2$, to
\[
 A=C(L_1),\quad A_-=C(L_1^\perp),\quad B=C(L_2),\quad B_-=C(L_2^\perp),\qquad\emptyset\ne L_i^\perp\subsetneq L_i\subsetneq\cE .
\]
Consider the decreasing sets
\[
 L^{(5)}=\{1,X,X^2,X^3,Y\},\quad L^{(6)}=L^{(5)}\cup\{XY\},\quad L^{(7)}=L^{(6)}\cup\{X^2Y\},
\]
whose reflected complements are $\{1,X,X^2\}$, $\{1,X\}$ and $\{1\}$.

\begin{proposition}\label{prop:binary}
The conditions \eqref{eq:frob} hold if and only if $L_1\in\{L^{(5)},L^{(6)},L^{(7)}\}$ and $L_2\in\{L^{(5)},L^{(7)}\}$. The six resulting codes are pure and have distance $4$. Their minimum locality for single erasures is $\rmin(2)=3$ if $L_2=L^{(5)}$ and $\rmin(2)=7$ if $L_2=L^{(7)}$. See Table~\ref{tab:binary}.
\end{proposition}
\begin{proof}
On $H_2$ we have $Y^2=Y+X^3$ and $x^4=x$. Let $L$ be decreasing with $\emptyset\ne L^\perp\subsetneq L\subsetneq\cE$ and $C(L^\perp)^{(2)}\subseteq C(L)$. If $X^3\notin L$, then $Y=(X^3)^*\in L^\perp$, and $\ev(Y)^{(2)}=\ev(Y+X^3)\in C(L)$ would force $X^3\in L$. So $L$ contains $1,X,X^2,X^3$, and it has more than four elements. Its monomials divisible by $Y$ are then $Y$, or $Y,XY$, or $Y,XY,X^2Y$, which gives the three sets above. For these, $C(L^\perp)^{(2)}\subseteq C(L)$ holds because the squares of $1,X,X^2$ are $1,X^2,X$. Moreover $C(L^\perp)^{(2)}=C(L^\perp)$ holds for $L^{(5)}$ and $L^{(7)}$ but not for $L^{(6)}$.

On each of the three sets the minimum of $\sigma$ is $\sigma(X^3)=2$, so $d(C(L))=2$, while $d(C(L^\perp))=4,6,8$. Hence $d(A\setminus A_-)=d(A)=2$ and $d(B\setminus B_-)=2$ by \eqref{eq:reldist}, and the quantum distance is $4$. By \eqref{eq:sstar}, $s_*=\min\{d(B_-),\,2d(A_-)\}$, which is $4$ for $L_2=L^{(5)}$ and $8$ for $L_2=L^{(7)}$. So the codes are pure, and Corollary~\ref{cor:recovery}(iii) gives $\rmin(2)\ge3$, respectively $\rmin(2)\ge7$. For $L_2=L^{(7)}$ a row is a recovery set with seven helpers. For $L_2=L^{(5)}$ and a position $(P,P')$, choose distinct $\alpha,\beta\in\F_4$ different from the first coordinate of $P'$. The evaluation $\vb\in B_-$ of $(X-\alpha)(X-\beta)$ has weight $4$ and is nonzero at $P'$, and $\ve_P\ot \vb$ is a check. No word of the constituent is nonzero at exactly one position of its support, so this support is a recovery set with three helpers.
\end{proof}

\begin{table}[htbp]
\centering\small
\begin{tabular}{@{}ccccc@{}}
\toprule
$L_1$ & $L_2$ & $\dim E(A)$ & quantum code & $(\rmin(2),2)$\\
\midrule
$L^{(5)}$&$L^{(5)}$&34&$\Q{64,4,4}_2$&$(3,2)$\\
$L^{(6)}$&$L^{(5)}$&36&$\Q{64,8,4}_2$&$(3,2)$\\
$L^{(7)}$&$L^{(5)}$&38&$\Q{64,12,4}_2$&$(3,2)$\\
$L^{(5)}$&$L^{(7)}$&38&$\Q{64,12,4}_2$&$(7,2)$\\
$L^{(6)}$&$L^{(7)}$&44&$\Q{64,24,4}_2$&$(7,2)$\\
$L^{(7)}$&$L^{(7)}$&50&$\Q{64,36,4}_2$&$(7,2)$\\
\bottomrule
\end{tabular}
\caption{The binary two-level family on $H_2\times H_2$. All codes are pure.}\label{tab:binary}
\end{table}
The two $\Q{64,12,4}_2$ codes have minimum localities $3$ and $7$.

\section{Multi-level codes}\label{sec:multilevel}
The codes of \cite{LLLLimp2026} generalise the two-level code in two independent directions: the code on the first factor, which carries the rows, may depend on the degree in the variable of the second factor, and the first factor may itself be a product of several lines. In the array picture of Section~\ref{sec:twolevel} each constituent of the CSS codes of \cite[Definition 12]{LLLLimp2026} is, up to a coordinatewise scaling of the second one,
\[
 (\F^{n_1}\ot\RS_{\ell})+\sum_{i=1}^{h}C(L_i)\ot\RS_{\ell+i},
\]
where the Reed--Solomon codes live on a line with $2\ell+h$ points, $L_1\supseteq\cdots\supseteq L_h$ are decreasing sets of exponent vectors, and $C(L_i)$ is the corresponding monomial code on a product of lines with $n_1$ points; the two constituents use two such chains. In \cite{LLLLimp2026} the numbers $h$ and $\ell+1$ are called $s$ and $\delta_0$. For $h=1$ this is the two-level code \eqref{eq:E}. In this section the first factor is a product of curves and lines, and we treat the Euclidean and the Hermitian construction.

\subsection{Chains of decreasing sets}\label{sec:chains}
Let $\cP$ be a product of point sets as in Proposition~\ref{prop:product}, with $N$ points, and let $\cY$ be a line subset with $n_2=2\ell+h$ points, where $\ell\ge1$ and $h\ge1$, in a further variable $Z$ and with multiplier $\vlam_2$. Put $\vlam=\vlam_\cP\ot\vlam_2$ and $\rho_i=\ell+h+1-i$ for $0\le i\le h$; this is the minimum distance of $\RS_{\ell+i}(\cY)$. A \emph{chain} $\mathcal L$ is a sequence $L_1\supseteq L_2\supseteq\cdots\supseteq L_h$ of decreasing subsets of $\cE$. Its \emph{multi-level code} is
\begin{equation}\label{eq:Eml}
 E(\mathcal L)=(\F^{N}\ot\RS_\ell(\cY))+\sum_{i=1}^{h}C(L_i)\ot\RS_{\ell+i}(\cY) .
\end{equation}
For $h=1$ this is \eqref{eq:E} with $B_-=\RS_\ell(\cY)$, $B=\RS_{\ell+1}(\cY)$ and $A=C(L_1)$. We say that the exponent $j$ has \emph{level} $0$ if $j<\ell$, and level $i\ge1$ if $j=\ell+i-1$. Because the sets of the chain are nested, $E(\mathcal L)$ consists, as in \eqref{eq:expansion}, of the arrays
\begin{equation}\label{eq:expml}
 \sum_{j<\ell+h}\va_j\ot\ev(Z^j)\qquad\text{with $\va_j\in\F^{N}$ if $j$ has level $0$, and $\va_j\in C(L_i)$ if $j$ has level $i\ge1$,}
\end{equation}
and the $\va_j$ are unique. So $E(\mathcal L)$ is spanned by the evaluations of the monomials $MZ^j$, where $M\in\cE$ if $j$ has level $0$ and $M\in L_i$ if $j$ has level $i\ge1$, and these monomials form a decreasing set on $\cP\times\cY$. The \emph{dual chain} $\mathcal L^-$ consists of the sets $L_i^-=L_{h+1-i}^\perp$, $1\le i\le h$.

\begin{proposition}\label{prop:mlbasic}\leavevmode
\begin{enumerate}
\item[\textup{(a)}] $E(\mathcal L)^\perp=\vlam\,E(\mathcal L^-)$.
\item[\textup{(b)}] Every word of $E(\mathcal L)$ outside $\F^N\ot\RS_\ell(\cY)$ has weight at least $\min\{\rho_i\,\sigma(M):1\le i\le h,\ M\in L_i\}$, and $d(E(\mathcal L))$ is the minimum of $\rho_0$ and this number.
\item[\textup{(c)}] For $M\in L_i$ and a set $\mathcal S$ of $\ell+i-1$ elements of $\cY$ the polynomial $W_M\prod_{z\in\mathcal S}(Z-z)$ gives a word of $E(\mathcal L)$ of weight $\rho_i\,\sigma(M)$, and in \eqref{eq:expml} this word has $\va_{\ell+i-1}=\ev(W_M)$.
\end{enumerate}
\end{proposition}
\begin{proof}
(a) Apply Proposition~\ref{prop:product}(a) to the $m+1$ point sets $\cX_1,\ldots,\cX_m,\cY$, with top monomial $TZ^{n_2-1}$. The reflection $MZ^j\mapsto M^*Z^{n_2-1-j}$ maps the exponents $j\ge\ell+h$ to those of level $0$ and the exponent of level $i$ to that of level $h+1-i$, because $n_2-1-(\ell+i-1)=\ell+(h+1-i)-1$. So the reflected complement of the monomial set of $\mathcal L$ is the monomial set of $\mathcal L^-$. (c) The monomials of $W_M$ divide $M$ and therefore lie in $L_{i'}$ for all $i'\le i$. The first factor is nonzero at $\sigma(M)$ points of $\cP$ and the second at $n_2-(\ell+i-1)=\rho_i$ points of $\cY$. (b) Write the word as in \eqref{eq:expml}, let $j$ be the largest exponent with $\va_j\ne\vzero$ and $i\ge1$ its level. Then $\va_j$ is a nonzero word of $C(L_i)$, of weight at least $\min_{M\in L_i}\sigma(M)$ by Proposition~\ref{prop:product}(b). At each position $P$ with $a_j(P)\ne0$ the row is the evaluation of a polynomial of degree $j$ in $Z$, so its weight is at least $n_2-j=\rho_i$. The nonzero words of $\F^N\ot\RS_\ell(\cY)$ have weight at least $\rho_0$, attained by $\ve_P\ot\vb$ with $\vb\in\RS_\ell(\cY)$ of weight $\rho_0$, while the bound outside $\F^N\ot\RS_\ell(\cY)$ is attained by the words of (c) whenever $L_1\ne\emptyset$.
\end{proof}

\begin{theorem}[Quantum codes from chains]\label{thm:decchain}
Let $\mathcal L$ and $\mathcal L'$ be chains.
\begin{enumerate}
\item[\textup{(a)}] \textup{(Euclidean construction.)} Let $\F=\F_q$ and $(L'_{h+1-i})^\perp\subseteq L_i$ for all $i$, and suppose that the sets $\Omega_i=\{M\in L_i:M^*\in L'_{h+1-i}\}$ are not all empty. Then the constituents $C_1=E(\mathcal L)$ and $C_2=\vlam E(\mathcal L')$ give, by Proposition~\ref{prop:constructions}\textup{(a)}, an $\Q{Nn_2,\ \sum_i\#\Omega_i,\ d}_q$ code with
\begin{equation}\label{eq:decbounds}
 \min_{i}\,\rho_i\min_{M\in L_i\cup L'_i}\sigma(M) \le d \le \min\bigl\{\rho_i\,\sigma(M),\,\rho_{h+1-i}\,\sigma(M^*)\bigr\}\quad\text{for all $i$ and $M\in\Omega_i$.}
\end{equation}
If $\mathcal L'=\mathcal L$ and $\vlam=c\vv^2$ for a constant $c$ and a multiplier $\vv$, the single constituent $\vv E(\mathcal L)$ gives the same parameters.
\item[\textup{(b)}] \textup{(Hermitian construction.)} Let $\F=\F_{q^2}$, let $\cY$ be a subset of $\gamma\F_q$ or of a fibre of the trace of $\F_{q^2}/\F_q$, and suppose that all entries of $\vlam_\cP^{q-1}$ are equal. Then there is a multiplier $\vv$ such that $C=\vv E(\mathcal L)$ has $C^{\hdual}=\vv E(\mathcal L^-)^{(q)}$, and $C^{\hdual}\subseteq C$ if and only if
\begin{equation}\label{eq:F}
 C(L_{h+1-i}^\perp)^{(q)}\subseteq C(L_i)\qquad(1\le i\le h).
\end{equation}
The conditions for $i$ and for $h+1-i$ are equivalent. If \eqref{eq:F} holds and $\#L_i+\#L_{h+1-i}>N$ for some $i$, Proposition~\ref{prop:constructions}\textup{(b)} gives a quantum code with parameters
\[
 \Q{Nn_2,\ \ \sum_{i=1}^{h}\bigl(\#L_i+\#L_{h+1-i}-N\bigr),\ \ d}_q,\qquad d\ge\min_i\ \rho_i\min_{M\in L_i}\sigma(M),
\]
with equality if this minimum is attained at an $i$ with $\min_{L_i}\sigma<\min_{L_{h+1-i}^\perp}\sigma$.
\item[\textup{(c)}] In both cases every row $\{P\}\times\cY$ is a recovery set for $\ell$ erasures, the code has locality $(\ell+h,\,\ell+1)$, and the smallest weight of a nonzero check word is
\begin{equation}\label{eq:mlsstar}
 s_*=\min\bigl\{\ell+h+1,\ \rho_i\,\sigma(M):1\le i\le h,\ M\in L_i^0\bigr\},
\end{equation}
where $L_i^0=L_{h+1-i}^\perp$ in \textup{(b)} and $L_i^0=L_{h+1-i}^\perp\cup(L'_{h+1-i})^\perp$ in \textup{(a)}. If $s_*=\ell+h+1$, then $\rmin(\delta)=\ell+h$ for every $2\le\delta\le\ell+1$.
\end{enumerate}
\end{theorem}
\begin{proof}
(a) By Proposition~\ref{prop:mlbasic}(a), $C_2^\perp=E(\mathcal L'^-)$ and $C_1^\perp=\vlam E(\mathcal L^-)$. By \eqref{eq:expml}, $C_2^\perp\subseteq C_1$ means $(L'_{h+1-i})^\perp\subseteq L_i$ for all $i$. Taking reflected complements, this is the same as $L_{h+1-i}^\perp\subseteq L'_i$ for all $i$, that is, $C_1^\perp\subseteq C_2$. As $\Omega_i=L_i\setminus(L'_{h+1-i})^\perp$, the dimension is $\dim E(\mathcal L)-\dim E(\mathcal L'^-)=\sum_i\#\Omega_i$. The words of $C_1\setminus C_2^\perp$ lie outside $\F^N\ot\RS_\ell(\cY)$, and the same holds for $\vlam^{-1}(C_2\setminus C_1^\perp)$; so the lower bound is Proposition~\ref{prop:mlbasic}(b) for $\mathcal L$ and for $\mathcal L'$. Let $M\in\Omega_i$. The word of Proposition~\ref{prop:mlbasic}(c) lies in $E(\mathcal L)$ and not in $E(\mathcal L'^-)$, because $W_M$ contains $M\notin(L'_{h+1-i})^\perp$ and normal forms are unique. In the same way $M^*\in L'_{h+1-i}\setminus L_i^\perp$ gives a word of $E(\mathcal L')\setminus E(\mathcal L^-)$ of weight $\rho_{h+1-i}\,\sigma(M^*)$. The last assertion follows as in Theorem~\ref{thm:quantum}(a).

(b) All entries of $\vlam_2^{q-1}$ are equal, because the differences of the elements of $\cY$ lie in a set $\gamma'\F_q$ and $\lambda_2(y)$ is the inverse of a product of $n_2-1$ such differences. So the multiplier $\vv$ exists as in the proof of Theorem~\ref{thm:quantum}(b). The codes $\RS_k(\cY)$ are invariant by Lemma~\ref{lem:frob}(ii). Hence $E(\mathcal L^-)^{(q)}$ is the set of the arrays \eqref{eq:expml} with $C(L_i^-)^{(q)}$ in place of $C(L_i)$, and it lies in $E(\mathcal L)$ exactly when \eqref{eq:F} holds. Taking duals and applying the Frobenius map turns the condition for $i$ into that for $h+1-i$, because $C(L)^\perp=\vlam_\cP C(L^\perp)$ and $\vlam_\cP^q$ is a constant multiple of $\vlam_\cP$. The dimension is $2\dim E(\mathcal L)-Nn_2$, and the lower bound is Proposition~\ref{prop:mlbasic}(b). For the equality let $i$ be as stated and $M\in L_i$ with $\sigma(M)=\min_{L_i}\sigma$. Then $\wt(\ev(W_M))=\sigma(M)<d(C(L_i^-))=d(C(L_i^-)^{(q)})$, so $\ev(W_M)\notin C(L_i^-)^{(q)}$ and the word of Proposition~\ref{prop:mlbasic}(c) is not a check word.

(c) The rows of the constituents lie in scalings of $\RS_{\ell+h}(\cY)$, an MDS code of distance $\ell+1$; apply Corollary~\ref{cor:recovery}(i). The check codes are scalings of $E(\mathcal L^-)$ and $E(\mathcal L'^-)$ in (a) and of $E(\mathcal L^-)^{(q)}$ in (b), which has the weights of $E(\mathcal L^-)$, so \eqref{eq:mlsstar} is Proposition~\ref{prop:mlbasic}(b). Let $s_*=\ell+h+1$ and $2\le\delta\le\ell+1$. Then $\delta\le s_*$, and $\delta$ does not exceed the distance, which is at least $\rho_h=\ell+1$. Corollary~\ref{cor:recovery}(iii) gives $\rmin(\delta)\ge\ell+h$, and any $\ell+h+\delta-1$ positions of a row form a recovery set, as in the proof of Theorem~\ref{thm:minloc}.
\end{proof}
For products of lines and the Euclidean construction, the duals and the dimension are \cite[Lemma 13]{LLLLimp2026}, the bounds \eqref{eq:decbounds} are \cite[Theorem 15, (14) and (15)]{LLLLimp2026}, and the statements on locality are \cite[Lemma 17 and Theorem 19]{LLLLimp2026}; a finer lower bound, valid for arbitrary codes on the first factor, is \cite[Lemma 14]{LLLLimp2026}. As for two levels, the codes have checks of weight $\ell+h+1$ supported in one row.

\begin{corollary}\label{cor:ksigma}
Every code of Theorem~\ref{thm:decchain}\textup{(a)} with distance at least $t$ has
\begin{equation}\label{eq:ksigma}
 k\ \le\ k_\sigma(t):=\sum_{i=1}^{h}\#\bigl\{M\in\cE:\ \rho_i\,\sigma(M)\ge t\ \text{ and }\ \rho_{h+1-i}\,\sigma(M^*)\ge t\bigr\}.
\end{equation}
The sets $L_i=\{M\in\cE:\rho_i\sigma(M)\ge t\}$ form a chain. It satisfies $L_{h+1-i}^\perp\subseteq L_i$ for all $i$ if and only if no pair $(i,M)$ has $\rho_i\sigma(M)<t$ and $\rho_{h+1-i}\sigma(M^*)<t$. In that case, and if $k_\sigma(t)>0$, the theorem with $\mathcal L'=\mathcal L$ gives a code with $k=k_\sigma(t)$ and $d\ge t$.
\end{corollary}
\begin{proof}
Count the pairs $(i,M)$ with $M\in\Omega_i$ and use \eqref{eq:decbounds}. The sets $L_i$ are decreasing by Proposition~\ref{prop:product}(c) and nested because $\rho_1>\cdots>\rho_h$. We have $M\in L_{h+1-i}^\perp$ if and only if $\rho_{h+1-i}\sigma(M^*)<t$, and $\Omega_i$ is the $i$th set in \eqref{eq:ksigma}.
\end{proof}
For products of lines the sets $\{M:\sigma(M)\ge\delta\}$ and the condition of the corollary go back to \cite[Section 3]{GHRG2018}: for each level $i$ the condition is the inclusion of \cite[Theorem 17]{GHRG2018} for the designed distances $\lceil t/\rho_i\rceil$ and $\lceil t/\rho_{h+1-i}\rceil$, and for $h=1$ and $\cP=\F_q^m$, where $C(\{\sigma\ge\delta\})$ is a hyperbolic code, it is characterised in \cite[Theorems 5 and 6]{GHR2015b}. On products of Hermitian point sets the codes $C(\{\sigma\ge\delta\})$ are those of \cite{GH2003}.

Assume $k_\sigma(t)>0$. If the sets in \eqref{eq:ksigma} are empty for $i\le j$ (so $2j<h$), and hence for $i>h-j$, the corollary can be applied with $\ell+j$ and $h-2j$ in place of $\ell$ and $h$, that is, to the chain with $L_i=\cE$ for $i\le j$ and $L_i=\emptyset$ for $i>h-j$. This does not change $k_\sigma(t)$, and the condition is then needed only for $j<i\le h-j$; the rows then lie in $\RS_{\ell+h-j}(\cY)$, so the code also has the row locality $(\ell+h-j,\,\ell+j+1)$. If $\cP$ is a line subset with $N$ points and $j$ is largest, the condition holds: at the exponent $e$ of $Z$ the set in \eqref{eq:ksigma} is nonempty if and only if some integer $a$ satisfies $t/(e+1)-1\le a\le N-t/(n_2-e)$, the condition fails only if some integer $a$ satisfies $N-t/(n_2-e)<a<t/(e+1)-1$, and $t/(e+1)+t/(n_2-e)$ is a convex function of $e$ that is symmetric about $(n_2-1)/2$. So on two lines the bound $k_\sigma(t)$ is attained whenever it is positive.

On a curve the set $\{\sigma\ge t\}$ can be larger than the largest initial segment with distance $t$, because $\sigma$ can increase with the weight: on $H_4$ the set $\{\sigma\ge4\}$ has $59$ elements, whereas $d(C_k)\ge4$ only for $k\le58$.

\subsection{Chains on a curve times a line}\label{sec:curvechains}
\begin{corollary}[Chains on a curve times a line]\label{thm:curvechain}
Let $\cX$ be an admissible point set with $n_1$ points and multiplier $\vlam_1$, let $\cY$ be a line subset with $2\ell+h$ points as before, and choose integers $n_1\ge\kappa_1\ge\kappa_2\ge\cdots\ge\kappa_h>n_1/2$. Let $L_i$ consist of the first $\kappa_i$ footprint monomials of $\cX$, so that $C(L_i)=C_{\kappa_i}(\cX)$.
\begin{enumerate}
\item[\textup{(a)}] If $\F=\F_q$, the Euclidean construction of Theorem~\ref{thm:decchain}\textup{(a)} with $\mathcal L'=\mathcal L$ gives a quantum code with parameters
\begin{equation}\label{eq:chainparam}
 \Q{n_1(2\ell+h),\ \ 2(\kappa_1+\cdots+\kappa_h)-hn_1,\ \ \min_{1\le i\le h}d(C_{\kappa_i}(\cX))\,(\ell+h+1-i)}_q .
\end{equation}
\item[\textup{(b)}] If $\F=\F_{q^2}$, all entries of $\vlam_1^{q-1}$ are equal, $\cY$ is a subset of $\gamma\F_q$ or of a fibre of the trace of $\F_{q^2}/\F_q$, and
\begin{equation}\label{eq:frobcurve}
 C_{n_1-\kappa_{h+1-i}}(\cX)^{(q)}\subseteq C_{\kappa_i}(\cX)\qquad(1\le i\le\lceil h/2\rceil),
\end{equation}
then the Hermitian construction of Theorem~\ref{thm:decchain}\textup{(b)} gives a quantum code with the parameters \eqref{eq:chainparam} over the alphabet of size $q$.
\item[\textup{(c)}] In both cases the locality is $(\ell+h,\,\ell+1)$, and $s_*$ is given by \eqref{eq:mlsstar} with $\min_{L_i^0}\sigma=d(C_{n_1-\kappa_{h+1-i}}(\cX))$. If the code is impure, then $s_*=\ell+h+1$ and $\rmin(\delta)=\ell+h$ for every $2\le\delta\le\ell+1$.
\end{enumerate}
\end{corollary}
\begin{proof}
By \eqref{eq:reflect} the set $L_i^-=L_{h+1-i}^\perp$ consists of the first $n_1-\kappa_{h+1-i}$ monomials, and $n_1-\kappa_{h+1-i}<n_1/2<\kappa_i$. So the conditions of Theorem~\ref{thm:decchain}(a) hold, $\Omega_i=L_i\setminus L_i^-$, and the dimension is $\sum_i(\kappa_i+\kappa_{h+1-i}-n_1)$. By \eqref{eq:dk} and \eqref{eq:band}, $\min_{\Omega_i}\sigma=\min_{L_i}\sigma=d(C_{\kappa_i}(\cX))<\min_{L_i^-}\sigma$ for every $i$. Hence the two bounds in \eqref{eq:decbounds} coincide. In (b) the conditions \eqref{eq:frobcurve} are the conditions \eqref{eq:F} for $i\le\lceil h/2\rceil$, which imply the others, and the equality case of Theorem~\ref{thm:decchain}(b) applies. Part (c) is Theorem~\ref{thm:decchain}(c). If the code is impure, then $s_*<d\le\rho_i\min_{L_i}\sigma<\rho_i\min_{L_i^-}\sigma$ for all $i$, hence $s_*=\ell+h+1$.
\end{proof}
For a constant chain $\kappa_1=\cdots=\kappa_h=k_1<n_1$ this is the code of Theorem~\ref{thm:main} with a line subset as second factor and $k_2=\ell+h$, because then $E(\mathcal L)=(\F^{n_1}\ot\RS_\ell(\cY))+(C_{k_1}(\cX)\ot\RS_{\ell+h}(\cY))$. In \eqref{eq:chainparam} level $i$ only needs $d(C_{\kappa_i})\ge d/(\ell+h+1-i)$, whereas a constant chain needs $d(C_{\kappa_1})\ge d/(\ell+1)$.

\begin{example}\label{ex:chainH2}
Let $\cX=H_2$ over $\F_4$, $\cY=\F_4$, $\ell=1$, $h=2$ and $(\kappa_1,\kappa_2)=(7,5)$. By Example~\ref{ex:H2} the code $E(\mathcal L)$ consists of the evaluations of
\[
 G_0(X,Y)+G_1(X,Y)\,Z+G_2(X,Y)\,Z^2,
\]
where $G_0$ is arbitrary, $G_1$ is a combination of the monomials $1,X,Y,X^2,XY,X^3,X^2Y$, and $G_2$ is a combination of $1,X,Y,X^2,XY$. Moreover $d(C_7)=2$ and $d(C_5)=3$, so \eqref{eq:chainparam} gives a $\Q{32,8,6}_4$ code with $s_*=4$ and $\rmin(2)=3$. The constant chain $(5,5)$ gives the code $\Q{32,4,6}_4$ of Table~\ref{tab:line}, with the same locality. Logical errors of weight $6$ are represented by $(X^3-1)(Z-z)$ and by $X(Y-\omega)(Z-z)(Z-z')$ with $z\ne z'$ in $\F_4$ and $\omega$ as in Example~\ref{ex:first}: on $H_2$ the first factors are nonzero at two and at three points.
\end{example}

\subsection{Chains in the Hermitian construction and the general case}\label{sec:hermchains}
\begin{remark}[The Frobenius conditions]\label{rem:mlfrob}
We have $\ev(M)^{(q)}=\ev(M^q)$.
\begin{enumerate}
\item[\textup{(i)}] By Lemma~\ref{lem:footprint}(ii) the normal form of $M^q$ is supported on monomials $R\in\cE$ with $w_j(R^{(j)})\le q\,w_j(M^{(j)})$ for all $j$, where $w_j$ is the weight on $\cX_j$. So \eqref{eq:F} holds if, for each $M\in L_{h+1-i}^\perp$, all such $R$ lie in $L_i$. For $m=1$ and initial segments this is Lemma~\ref{lem:frob}(i).
\item[\textup{(ii)}] On the full line $\F_{q^2}$ the normal form of $(X^{iq+j})^q$ is $X^{jq+i}$ for $0\le i,j<q$. So on a product of full lines \eqref{eq:F} says that swapping the two base-$q$ digits of every exponent maps $L_{h+1-i}^\perp$ into $L_i$.
\item[\textup{(iii)}] In general \eqref{eq:F} is decided by linear algebra, from the normal forms of the monomials $M^q$. This was done for the examples of Section~\ref{sec:mlexamples}.
\item[\textup{(iv)}] For the codes $C_k$ of one point set let $f(k')$ be the least $k$ with $C_{k'}^{(q)}\subseteq C_k$. Then \eqref{eq:frobcurve} reads $f(n_1-\kappa_{h+1-i})\le\kappa_i$. For $h=1$ this bounds $\kappa_1$ from below and hence the distance from above. For $h\ge2$ a large $\kappa_1$ allows a small $\kappa_h$. On $H_4$ over $\F_{16}$, for example, the values $f(1),\ldots,f(12)$ are $1,11,15,27,31,35,43,47,51,55,55,55$. A two-level code of Theorem~\ref{thm:main} needs $\kappa_1\ge55$, so $d(C_{\kappa_1})\le4$, and with rows on $T_4$ of locality $(3,2)$ its distance is at most $8$, as in Table~\ref{tab:herm}. The chain $(61,54)$ satisfies $f(10)=55\le61$, and $d(C_{61})=3$, $d(C_{54})=5$ give a $\Q{256,102,9}_4$ code. Chains reach distance $12$ here (Table~\ref{tab:chains}).
\end{enumerate}
\end{remark}

\begin{theorem}[A family attaining the bound \eqref{eq:part}]\label{thm:family}
Let $q$ be a prime power and let $h\ge1$, $\ell\ge1$ and $D\ge2$ be integers with $2\ell+h\le q$, $D\le q$ and $\ell+1\ge D(h-1)$. Let $\cY$ consist of $2\ell+h$ elements of $\F_q$ or of the trace kernel $T_q$. The Hermitian construction of Corollary~\ref{thm:curvechain}\textup{(b)} on $\F_{q^2}\times\cY$ with $\kappa_1=q^2-D+1$ and $\kappa_2=\cdots=\kappa_h=q^2-D$ gives an impure code
\[
 \Q{q^2(2\ell+h),\ \ h(q^2-2D)+2,\ \ D(\ell+h)}_q
\]
with $s_*=\ell+h+1$ and $\rmin(\delta)=\ell+h$ for every $2\le\delta\le\ell+1$. It meets the bound \eqref{eq:part} for the partition into rows with equality and is optimal for it.
\end{theorem}
\begin{proof}
The multiplier of the full line is constant (Example~\ref{ex:multipliers}(a)). By Remark~\ref{rem:mlfrob}(ii), $\RS_{k'}^{(q)}\subseteq\RS_\kappa$ holds on $\F_{q^2}$ for $k'\le q$ as soon as $(k'-1)q<\kappa$. The conditions \eqref{eq:frobcurve} concern $k'\in\{D-1,D\}$ and $\kappa\ge q^2-D$. For $h=1$ the only condition is $(D-2)q<q^2-D+1$, which holds as $D\le q$. For $h\ge2$ the conditions hold because $(D-1)q<q^2-D$ means $D<q$, and $D\le\ell+1\le q/2$. The codes $C_\kappa=\RS_\kappa$ have $d(\RS_{\kappa_1})=D$ and $d(\RS_{\kappa_i})=D+1$ for $i\ge2$, and $\kappa_i>q^2/2$. So \eqref{eq:chainparam} gives the distance $D(\ell+h)$, which for $h\ge2$ is the minimum of $D(\ell+h)$ and $(D+1)(\ell+1)$ because $\ell+1\ge D(h-1)$, and the dimension $2(q^2-D+1)+2(h-1)(q^2-D)-hq^2$. The code is impure because $s_*\le\ell+h+1<2(\ell+h)\le d$; the rest is Corollary~\ref{thm:curvechain}(c). Finally let $n=q^2(2\ell+h)$, $r=\ell+h$, $\delta=\ell+1$ and $d=Dr$. Then $n/(r+\delta-1)=q^2$ and $\lceil(d-1)/r\rceil=D$, so the right side of \eqref{eq:part} is
\[
 q^2(2\ell+h)-2(Dr-1)-2\ell(q^2-D)=hq^2-2Dh+2,
\]
which is the dimension. For $d+1$ we have $\lceil d/r\rceil=D$ again, and the right side is smaller by $2$.
\end{proof}
For $h=1$ these are the codes of Section~\ref{sec:twolines}. For $h\ge2$ the codes of \cite[Theorem 25]{LLLLimp2026}, and for $q=2D$ those of \cite[Lemma 21]{LLLLimp2026}, have the same alphabet, distance and locality, with $q$ in place of $q^2$ in the length and the dimension: there the first factor is a subset of the alphabet field. The Hermitian construction thus multiplies the length by $q$. The smallest case with $h=2$ is $q=4$, $\ell=1$, $D=2$. On $\F_{16}\times T_4$ the code $E(\mathcal L)$ consists of the evaluations of $G_0(X)+G_1(X)Z+G_2(X)Z^2$ with $\deg G_1\le14$ and $\deg G_2\le13$, the check code has $C(L_1^-)^{(4)}=\Span\{\vone,\ev(X^4)\}$ and $C(L_2^-)^{(4)}=\Span\{\vone\}$ on its two levels, and the quantum code is $\Q{64,26,6}_4$ with minimum locality $3$. Every code of \cite[Definition 12]{LLLLimp2026} over $\F_4$ with length $64$, the same row locality and distance at least $6$ has $k\le24$ (Table~\ref{tab:chains}).

\begin{remark}[Arbitrary chains and flags]\label{rem:general}
The arguments of Section~\ref{sec:twolevel} apply to $E(\cA)=(\F^{n_1}\ot B_0)+\sum_{i=1}^{h}A_i\ot B_i$ for arbitrary codes $A_1\supseteq\cdots\supseteq A_h$ in $\F^{n_1}$ and $\{\vzero\}\ne B_0\subsetneq\cdots\subsetneq B_h$ in $\F^{n_2}$. They give
\[
 E(\cA)^\perp=(\F^{n_1}\ot B_h^\perp)+\sum_{i=1}^{h}A_i^\perp\ot B_{i-1}^\perp ,
\]
which is also a case of the duality of matrix-product codes \cite{BN2001}, \cite[Theorem 3]{GHR2015b}. Moreover, with $\rho_0=d(B_0)$ and $\rho_i=d(B_i\setminus B_{i-1})$, every word of $E(\cA)$ outside $\F^{n_1}\ot B_0$ has weight at least $\min_i\rho_i\,d(A_i)$, while $d(E(\cA)\setminus E(\cA^0))\le\min_i\rho_i\,d(A_i\setminus A_i^0)$ for a chain with $A_i^0\subseteq A_i$. With these facts parts (a) and (b) of Theorem~\ref{thm:decchain} carry over to chains of arbitrary codes and to flags with $B_i^\perp=\vlam_2B_{h-i}$; the $i$th summand of the dimension is then multiplied by $\dim B_i-\dim B_{i-1}$, and in (b) we assume that all entries of $\vlam_2^{q-1}$ are equal and that the flag is invariant under the Frobenius map. For the code $C=\vv E(\cA)$ of (b), as in Theorem~\ref{thm:quantum}(b), invariance of $B_0$ is necessary for $C^{\hdual}\subseteq C$ if $A_1\ne\F^{n_1}$. In place of (c), every row is a recovery set for $d(B_h)-1$ erasures if $d(B_h)\ge2$.

In the Euclidean construction the row direction can then be a curve: on $H_2\times H_2$ with the flag $C_3\subset C_4\subset C_5$, where $(\rho_0,\rho_1,\rho_2)=(5,4,3)$, the chain $(C_7,C_5)$ gives a $\Q{64,8,8}_4$ code with locality $(6,3)$ and $s_*=5$, to be compared with the code $\Q{64,4,9}_4$ of Example~\ref{ex:first}. More generally, let the row direction be a single point set $\cX'$ as in Section~\ref{sec:setting} satisfying the hypothesis of Theorem~\ref{thm:sharp} with $n_2=2\ell+h$ points, footprint monomials $M'_0,\ldots,M'_{n_2-1}$ in weight order and order bound $\sigma'$ (or a product of such factors as in Proposition~\ref{prop:product}, using the iterated block ordering in place of the weight order), and let $L$ be a decreasing set of monomials $MM'_j$ on $\cP\times\cX'$ with $L^\perp\subsetneq L$ that contains all those with $j<\ell$ and none with $j\ge\ell+h$. In the block ordering a word of $C(L)$ outside $C(L^\perp)$ then has a leading monomial $MM'_j$ with $\ell\le j<\ell+h$, so for the constituents $C(L)$ and $\vlam C(L)$ the bounds \eqref{eq:decbounds} hold with $\sigma'(M'_{\ell+i-1})$ in place of $\rho_i$ and with the sets $L_i=\{M:MM'_{\ell+i-1}\in L\}$, which need not be nested (Propositions~\ref{prop:mult} and~\ref{prop:product}). For $\ell=n_2-k_2$ and $h=2k_2-n_2$ let $L$ consist of all $MM'_j$ with $j<\ell$ and of those with $\ell\le j<\ell+h$ and $\sigma(M)\sigma'(M'_j)\ge d$. Then the dimensions $4$, $57$, $51$ and $369$ of the codes with $d=90$, $240$, $588$ and $897$ in Table~\ref{tab:whole} rise to $14$, $59$, $53$ and $399$, at the same length, distance and row locality.

In the Hermitian construction a flag $C_\ell\subset\cdots\subset C_{\ell+h}$ on $\cX_{q,2,u}$ with $u>1$ and $\ell\ge2$ requires $A_1=\F^{n_1}$, because $C_\ell$ is not invariant (Lemma~\ref{lem:frob}(iii)). Flags that are not invariant can be used if $C^{\hdual}\subseteq C$ is verified as in Remark~\ref{rem:mlfrob}(iii); the codes that we found in this way are pure. For example, on $H_3\times H_3$ the flag $C_1\subset\cdots\subset C_{26}$ of the second factor and the chain $A_i=C(\{M:\rho_i\sigma(M)\ge6\})$ give a pure $\Q{729,655,6}_3$ code with row locality $(26,2)$.
\end{remark}

\subsection{Examples}\label{sec:mlexamples}
Tables~\ref{tab:chains} and~\ref{tab:three} list single-chain codes, $\mathcal L'=\mathcal L$. The distance of every listed code is known exactly, because only chains for which the bounds of Theorem~\ref{thm:decchain} coincide were admitted. For each $d$ Table~\ref{tab:chains} gives the largest dimension $k$ that we found for distance at least $d$, for three constructions: the \emph{two-level} code of Theorem~\ref{thm:main}, that is, a constant chain of codes $C_k$; a \emph{chain of codes $C_k$} as in Corollary~\ref{thm:curvechain}, with $(\kappa_1,\ldots,\kappa_h)$, where all chains were enumerated; and a \emph{chain of decreasing sets} $L_i=\{M:\rho_i\sigma(M)\ge t\}$ as in Theorem~\ref{thm:decchain}, with $(\#L_1,\ldots,\#L_h)$, which equal the $\kappa_i$ when the threshold sets are initial segments and otherwise describe a chain that no initial segments give, and where all thresholds $t$ were tried. Table~\ref{tab:three} has the last of these columns and one for a single threshold set, see its caption. All codes are impure with $s_*=r+1$, so the displayed localities are minimum localities, $r=\rmin(\delta')$ for $2\le\delta'\le\delta$, by Theorem~\ref{thm:decchain}(c). The column $\kpart$ is the bound \eqref{eq:part} for the partition into rows, evaluated at the displayed $d$, and a circle marks a code that is optimal for it. The last column is
\begin{equation}\label{eq:klines}
 \klines:=\max_{\cP}\,k_\sigma(d),
\end{equation}
the maximum of \eqref{eq:ksigma} over all products of lines $\cP$ with $n_1$ points and at most $q$ points per line, for the same $\ell$ and $h$; here $n_1$ is the number of points of our first factor, $q$ the alphabet size and $d$ the displayed distance. By Corollary~\ref{cor:ksigma}, \emph{every code of \cite[Definition 12]{LLLLimp2026} over $\F_q$ with the same length, row locality and distance at least $d$ has $k\le\klines$}. The same row locality means the same $\ell$ and $h$; codes with rows of another size are not covered, even if their minimum locality is the same. An entry ``n.a.''\ means that no such product of lines exists. The sets $\cY_4$, $T_5'$ and $T_7'$ consist of four elements of $\F_9$, $T_5$ and $T_7$, and $T_7''$ of six elements of $T_7$.

\begin{table}[htbp]
\centering\footnotesize
\setlength{\tabcolsep}{3.5pt}
\begin{tabular}{@{}lcrrrllrr@{}}
\toprule
Point sets & $(r,\delta)$ & $n$ & $d$ & two-level & chain of codes $C_k$ & chain of decr.\ sets & $\kpart$ & $\klines$\\
 & & & & $k$ & $k$\ \ $(\kappa_1,\ldots,\kappa_h)$ & $k$\ \ $(\#L_1,\ldots,\#L_h)$ & & \\
\midrule
\multicolumn{9}{@{}l}{\emph{Euclidean construction; the alphabet is the coordinate field}}\\
$H_2\times\F_4$ & $(3,2)$ & 32 & 6 & 4 & 8\ $(7,5)$ & 8\ $(7,5)$ & 10 & 8\\
$H_3\times\cY_4$ & $(3,2)$ & 108 & 18 & 10 & 18\ $(20,16)$ & 18\ $(20,16)$ & 32 & 10\\
$H_3\times\cY_4$ & $(3,2)$ & 108 & 22 & 2 & 8\ $(17,14)$ & 8\ $(17,14)$ & 26 & 2\\
$H_4\times T_4$ & $(3,2)$ & 256 & 8 & 104 & 110\ $(61,58)$ & 112\ $(61,59)$ & 120 & 112\\
$H_4\times T_4$ & $(3,2)$ & 256 & 24 & 64 & 74\ $(53,48)$ & 74\ $(53,48)$ & 98 & 60\\
$H_4\times T_4$ & $(3,2)$ & 256 & 52 & 4 & 20\ $(41,33)$ & 20\ $(41,33)$ & 60 & 0\\
$H_4\times\F_{16}$ & $(9,8)$ & 1024 & 208 & 4 & 8\ $(35,33)$ & 8\ $(35,33)$ & 36 & 0\\
$H_8\times T_8$ & $(5,4)$ & 4096 & 400 & 516 & 556\ $(405,385)$ & 556\ $(405,385)$ & 706 & 212\\
$H_8\times T_8$ & $(5,4)$ & 4096 & 912 & 4 & 94\ $(302,257)$ & 94\ $(302,257)$ & 300 & 0\\
\midrule
\multicolumn{9}{@{}l}{\emph{Hermitian construction; the coordinate field is $\F_{q^2}$ and the alphabet has size $q$}}\\
$\F_{16}\times T_4$ & $(3,2)$ & 64 & 6 & 24 & 26\ $(15,14)$ & 26\ $(15,14)$ & 26$^{\circ}$ & 24\\
$\F_{16}\times T_4$ & $(3,2)$ & 64 & 12 & -- & 16\ $(13,11)$ & 16\ $(13,11)$ & 18 & 6\\
$H_4\times T_4$ & $(3,2)$ & 256 & 8 & 104 & 110\ $(61,58)$ & 112\ $(61,59)$ & 120 & 106\\
$H_4\times T_4$ & $(3,2)$ & 256 & 9 & -- & 102\ $(61,54)$ & 106\ $(61,56)$ & 118 & 94\\
$H_4\times T_4$ & $(3,2)$ & 256 & 12 & -- & 94\ $(58,53)$ & 100\ $(59,55)$ & 114 & 88\\
$\F_{25}\times T_5'$ & $(3,2)$ & 100 & 6 & 42 & 44\ $(24,23)$ & 44\ $(24,23)$ & 44$^{\circ}$ & 42\\
$\cX_{5,2,2}\times T_5'$ & $(3,2)$ & 180 & 9 & 66 & 70\ $(41,39)$ & 72\ $(42,39)$ & 80 & 60\\
$H_5\times T_5'$ & $(3,2)$ & 500 & 12 & -- & 208\ $(119,110)$ & 220\ $(120,115)$ & 236 & 204\\
$H_5\times T_5$ & $(4,2)$ & 625 & 10 & 315 & 337\ $(122,119,115)$ & 343\ $(122,120,117)$ & 363 & 327\\
$\F_{49}\times T_7''$ & $(4,3)$ & 294 & 12 & 86 & 88\ $(47,46)$ & 88\ $(47,46)$ & 88$^{\circ}$ & 82\\
$\cX_{7,2,4}\times T_7'$ & $(3,2)$ & 700 & 9 & 298 & 318\ $(172,162)$ & 328\ $(172,167)$ & 340 & 316\\
\bottomrule
\end{tabular}
\caption{Chains with a line in the row direction (Theorem~\ref{thm:decchain} and Corollary~\ref{thm:curvechain}): largest $k$ found for distance at least $d$; the decreasing sets are sets $\{M:\rho_i\sigma(M)\ge t\}$. The number of levels is $h=2$, except for $H_5\times T_5$, where $h=3$.}\label{tab:chains}
\end{table}

\emph{Comments on Table~\ref{tab:chains}.} The Euclidean part contains four rows of Table~\ref{tab:line} in the column of the two-level code: the dimensions of $\Q{32,4,6}_4$, $\Q{256,4,52}_{16}$, $\Q{1024,4,208}_{16}$ and $\Q{4096,4,912}_{64}$ rise to $8$, $20$, $8$ and $94$. For the last one, $d(C_{257})=228$ and $d(C_{302})=183$ on $H_8$, so the chain $(302,257)$ has distance $\min\{5\cdot183,\,4\cdot228\}=912$. In seven of the nine rows the chains have more logical qudits than every code of \cite[Definition 12]{LLLLimp2026} with the same alphabet, length and row locality and distance at least $d$; in the rows $H_2\times\F_4$ and $H_4\times T_4$, $d=8$, the bound $\klines$ is attained and both constructions yield the same parameters (though not necessarily equivalent codes). None of the codes on curves attains $\kpart$.

In the Hermitian part the three marked codes belong to the family of Theorem~\ref{thm:family}; the code on $\F_{49}\times T_7''$ also exceeds the pure bound \eqref{eq:exc}, by $2$. A dash in the column of the two-level code means that the Frobenius condition excludes this distance for the codes of Theorem~\ref{thm:main} (Remark~\ref{rem:mlfrob}(iv)). In every row the best code has more logical qudits than any code of \cite[Definition 12]{LLLLimp2026} over $\F_q$ with the same length and row locality and distance at least $d$. The row $H_4\times T_4$, $d=8$, improves the code $\Q{256,104,8}_4$ of Table~\ref{tab:herm} to $\Q{256,112,8}_4$.

\begin{table}[htbp]
\centering\footnotesize
\setlength{\tabcolsep}{3.5pt}
\begin{tabular}{@{}lcrrrlrr@{}}
\toprule
Point sets & $(r,\delta)$ & $n$ & $d$ & one set & chain of decr.\ sets & $\kpart$ & $\klines$\\
 & & & & $k$ & $k$\ \ $(\#L_1,\ldots,\#L_h)$ & & \\
\midrule
\multicolumn{8}{@{}l}{\emph{Hermitian construction; alphabets of size $3$ and $4$}}\\
$\F_9\times\F_9\times T_3$ & $(2,2)$ & 243 & 6 & 75 & 75\ $(78)$ & 77 & 71\\
$\F_9\times\F_9\times T_3$ & $(2,2)$ & 243 & 18 & 41 & 41\ $(61)$ & 65 & 19\\
$\cX_{3,2,2}\times\F_9\times T_3$ & $(2,2)$ & 405 & 12 & 111 & 111\ $(123)$ & 125 & n.a.\\
$H_3\times\F_9\times T_3$ & $(2,2)$ & 729 & 18 & 187 & 187\ $(215)$ & 227 & 141\\
$H_3\times H_3\times T_3$ & $(2,2)$ & 2187 & 12 & 695 & 695\ $(712)$ & 719 & 673\\
$\F_{16}\times\F_{16}\times T_4$ & $(3,2)$ & 1024 & 8 & 492 & 496\ $(253,251)$ & 504 & 484\\
$\F_{16}\times\F_{16}\times T_4$ & $(3,2)$ & 1024 & 30 & 348 & 384\ $(233,215)$ & 474 & 252\\
$H_4\times H_4\times T_4$ & $(3,2)$ & 16384 & 28 & 7836 & 7900\ $(4039,4007)$ & 8156 & 7496\\
\midrule
\multicolumn{8}{@{}l}{\emph{Euclidean construction; alphabets of size $4$ and $9$}}\\
$H_2\times\F_4\times\F_4$ & $(3,2)$ & 128 & 9 & 24 & 36\ $(28,22)$ & 54 & 34\\
$H_2\times H_2\times\F_4$ & $(3,2)$ & 256 & 9 & 76 & 92\ $(59,51)$ & 118 & 94\\
$H_3\times\F_9\times\cY_4$ & $(3,2)$ & 972 & 24 & 342 & 370\ $(221,207)$ & 456 & 358\\
$H_3\times H_3\times\cY_4$ & $(3,2)$ & 2916 & 24 & 1254 & 1294\ $(698,678)$ & 1428 & 1302\\
$H_3\times H_3\times\cY_4$ & $(3,2)$ & 2916 & 81 & -- & 730\ $(582,512)$ & 1352 & 728\\
\bottomrule
\end{tabular}
\caption{Three factors (Theorem~\ref{thm:decchain}): largest $k$ for distance at least $d$ among the chains of sets $\{M:\rho_i\sigma(M)\ge t\}$ on the product of the first two factors. The column ``one set'' is the best code with $L_1=\cdots=L_h=\{M:\sigma(M)\ge x\}$ for a threshold $x$.}\label{tab:three}
\end{table}

\emph{Comments on Table~\ref{tab:three}.} The first factor is a product $\cX_1\times\cX_2$ and the row direction is a line. For rows on $T_3$ we have $h=1$, and the code is a two-level code with $A=C(L_1)$ on a product, as in Remark~\ref{rem:choices}(iv). In the Hermitian part every code has more logical qudits than any code of \cite[Definition 12]{LLLLimp2026} over the same alphabet with the same length and row locality and distance at least $d$; for length $405$ there is none. The reason is that of Section~\ref{sec:longer}: over $\F_q$ each line of \cite{LLLLimp2026} has at most $q$ points, while the Hermitian construction uses lines with $q^2$ points and Hermitian curves with $q^3$ points (and extended norm-trace curves over $\F_{q^2}$ can have even more points when $q$ is a proper prime power). In this part the alphabet and the length force the row size, three points for $q=3$ and four for $q=4$, so the condition on the row locality can be dropped. In the Euclidean part the picture is mixed. One curve and one line as first factor are better than products of lines with the same number of points. Two copies of a small curve are not: on $H_2\times H_2\times\F_4$ products of lines with $64$ points give more, and on $H_3\times H_3\times\cY_4$ products of lines with $729$ points are better for $d=24$ and slightly worse for $d=81$; in these three cases $\klines$ is attained. By Corollary~\ref{cor:ksigma} the Euclidean entries for chains of decreasing sets in both tables cannot be improved by other chains of decreasing sets on the same point sets.

\section{Comparison with products of lines}\label{sec:grid}
\subsection{The case of two lines}\label{sec:twolines}
Let both factors be line subsets of $\F_q$, with $n_1$ and $n_2$ elements. Theorem~\ref{thm:main} gives codes with
\begin{equation}\label{eq:grid}
\begin{gathered}
 \Q{n_1n_2,\ (2k_1-n_1)(2k_2-n_2),\ (n_1-k_1+1)(n_2-k_2+1)}_q,\\
 (r,\delta)=(k_2,\,n_2-k_2+1),\qquad s_*=\min\{k_2+1,\ (k_1+1)(n_2-k_2+1)\}.
\end{gathered}
\end{equation}
For the sets of roots of $X^{n_i}-X$, where $n_i-1$ divides $q-1$, these are the parameters of \cite[Proposition 6]{GHMM2026b}, whose monomial sets (8) and (10) are those of $E(A)$ and $E(A_-)$; there $n_1$ and $n_2$ are called $H$ and $V$. For arbitrary subsets the Euclidean construction of Theorem~\ref{thm:main} gives the codes of \cite{LLLLimp2026} with the same proper constant chain ($k_1<n_1$) in both constituents (while Corollary~\ref{thm:curvechain} also includes the full-space endpoint $k_1=n_1$). That paper removed the divisibility conditions. It also shows that the codes \eqref{eq:grid} with $2k_2-n_2=1$ are optimal for the bound \eqref{eq:part}, that those with $2k_2-n_2\ge2$ are not, and that suitable nonconstant chains are optimal \cite[Section IV-A]{LLLLimp2026}. Chains on curves and chains for the Hermitian construction are treated in Section~\ref{sec:multilevel}.

The multipliers are those of Example~\ref{ex:multipliers}(a). For the root sets of \cite{GHMM2026b} they are constant if and only if the characteristic divides $n_1$ and $n_2$. In that case $E(A)^\perp=E(A_-)\subseteq E(A)$, and the single-code construction of \cite{GHMM2026b} applies. In the remaining cases one uses the multipliers as in Theorem~\ref{thm:quantum}(a), with two constituents in general, which is the construction of \cite{LLLLimp2026}. The parameters and localities are not affected.

The Hermitian construction is not considered in \cite{LLLLimp2026}, and while \cite[Section 2.3]{GHMM2026b} formulates a general Hermitian construction, it applies that section to its CSS examples only through scalar extension, which leaves the parameters unchanged. Theorem~\ref{thm:main}(b) applies to two lines with points in $\F_{q^2}$, for instance to $\F_{q^2}\times\cY$ with $\cY\subseteq\F_q$.
With $2R-1\ge3$ points in $\cY$, $k_2=R$ and $k_1=q^2-D+1$, where $2\le D\le q$, this is the case $h=1$ of Theorem~\ref{thm:family}: the impure codes $\Q{q^2(2R-1),\,q^2-2D+2,\,DR}_q$ with $\rmin(\delta)=R$ for $2\le\delta\le R$. They attain the bound \eqref{eq:part} and exceed the pure bound \eqref{eq:exc} for the locality $(R,R)$, by $(R-1)(D-1-\lfloor(D-1)/R\rfloor)$; for $D=2$ the parameters are those of \cite[Theorem 27]{LLLLimp2026}. For $q=3$, $R=2$ and $D=3$ the code is $\Q{27,5,6}_3$, whereas the inequalities \cite[(15)]{LLLLimp2026} leave $k\le3$ for the codes of \cite[Definition 12]{LLLLimp2026} over $\F_3$ of length $27$ and distance at least $6$.

\subsection{Longer codes for the same alphabet and locality}\label{sec:longer}
For a Euclidean two-line grid code over $\F_q$ with row locality $(r,\delta)$ we have $n_2=r+\delta-1$ and $n_1\le q$, hence $n\le q(r+\delta-1)$. With a curve as first factor and a line subset as second factor the length is $n_1(r+\delta-1)$, where $n_1$ is the number of points of the curve. For $q=t^2$ the Hermitian point set $H_t$ has $q^{3/2}$ points, and in the Hermitian construction, where the coordinate field is $\F_{q^2}$, the Hermitian curve $H_q$ already has $q^3$ points (and extended norm-trace curves over $\F_{q^2}$ can have even more when $q$ is a proper prime power). For instance the codes $\Q{81,1,22}_9$ and $\Q{4096,4,912}_{64}$ of Table~\ref{tab:line} and $\Q{225,33,15}_5$ of Table~\ref{tab:herm} are $3$, $8$ and $9$ times as long as the longest grid codes with the same alphabet and row locality. These are gains in length, not in rate or relative distance. Still, the longest grid code with $q=9$, $k=1$ and row locality $(2,2)$ has length $27$ and distance $10$, against distance $22$ for the first of these codes. Long codes also arise from a product of $m\ge2$ lines as first factor \cite{LLLLimp2026}; Section~\ref{sec:matched} compares the distances, and Tables~\ref{tab:chains} and~\ref{tab:three} compare the dimensions at equal alphabet, length and row locality, for distance at least $d$.

\subsection{Equal alphabet, length and dimension}\label{sec:matched}
We compare with the two-line codes \eqref{eq:grid} and with the codes of \cite{LLLLimp2026} on more lines. For the latter we use the following bound. Let such a code be defined on a product of lines with $h_1,\ldots,h_{m+1}$ points, the last line carrying the rows. The inequalities \cite[(15)]{LLLLimp2026} bound its distance by $\prod_j(h_j-\alpha_j)$ and by $\prod_j(\alpha_j+1)$ for some exponent vector $\valpha$. So $d^2$ is at most the product of these two numbers, and since $(h-\alpha)(\alpha+1)\le((h+1)/2)^2$,
\begin{equation}\label{eq:cartbound}
 d\le\prod_{j=1}^{m+1}\frac{h_j+1}{2}.
\end{equation}
So a first factor with $N=h_1\cdots h_m$ points contributes at most $\prod_{j=1}^m\frac{h_j+1}{2}=\frac{N}{2^m}\prod_{j=1}^m\bigl(1+\frac{1}{h_j}\bigr)$ to the distance, which is close to $N/2^m$ when $m$ is fixed and the $h_j$ are large. For an admissible point set with $N$ odd and $k_1=(N+1)/2$ we have $d(C_{k_1})=(N+1-(a-1)(b-1))/2$ by \eqref{eq:oddN}, which is about $N/2$ for the Hermitian curve.

\begin{proposition}\label{prop:matched}
Let $u$ be an odd prime power and $q=u^2$.
\begin{enumerate}
\item[\textup{(a)}] The point set $H_u\times T_u$ with $k_1=(u^3+1)/2$ and $k_2=(u+1)/2$ gives an impure single-code CSS code
\[
 \Q{q^2,1,(u^4+2u+1)/4}_q\qquad\text{with}\qquad\rmin(\delta)=\frac{u+1}{2}\quad\Bigl(2\le\delta\le\frac{u+1}{2}\Bigr).
\]
\item[\textup{(b)}] The only code \eqref{eq:grid} on two lines with $n=q^2$ and $k=1$ is the impure code
\[
 \Q{q^2,1,(u^2+1)^2/4}_q\qquad\text{with}\qquad\rmin(\delta)=\frac{u^2+1}{2}\quad\Bigl(2\le\delta\le\frac{u^2+1}{2}\Bigr).
\]
It is optimal for the bound \eqref{eq:part} \cite[Theorem 24]{LLLLimp2026}.
\item[\textup{(c)}] Every code of \cite[Definition 12]{LLLLimp2026} over $\F_q$ of length $q^2$ whose rows have $u$ points has distance at most $(u^2+1)(u+1)^2/8$, which is less than $(u^4+2u+1)/4$. The bound is attained by a code with $k=1$ and $\rmin(\delta)=(u+1)/2$ for $2\le\delta\le(u+1)/2$.
\end{enumerate}
\end{proposition}
\begin{proof}
(a) By \eqref{eq:oddN} with $(N,a,b)=(u^3,u,u+1)$ we have $d_1=(u^3-u^2+u+1)/2$. On $T_u$ we have $d_2=(u+1)/2$ and $d_2^-=(u+3)/2<d_1d_2$. Both multipliers are constant. Apply Theorem~\ref{thm:main}. (b) The length forces $n_1=n_2=q$, and $k=1$ forces $k_1=k_2=(q+1)/2$. Then \eqref{eq:grid} gives the distance $((q+1)/2)^2$ and $s_*=(q+3)/2$, and the multipliers are constant. Apply Theorem~\ref{thm:main}(e). The optimality is the case $h_1=q$, $\delta_0=(q+1)/2$, $\kappa=1$ of the cited theorem. (c) The first factor is a product of $m\ge2$ lines with $h_1\cdots h_m=u^3$ and $h_j\le u^2$. Replacing two factors $h,h'$ by $hh'$ does not decrease the right side of \eqref{eq:cartbound}, because $(h+1)(h'+1)\le2(hh'+1)$, and for $m\ge3$ the two smallest factors have product at most $u^2$. So we may assume $m=2$. Then $u\le h_j\le u^2$, so $(h_1+1)(h_2+1)=u^3+h_1+h_2+1$ is largest for $\{h_1,h_2\}=\{u^2,u\}$, and \eqref{eq:cartbound} gives $d\le\frac{u+1}{2}\cdot\frac{(u^2+1)(u+1)}{4}$. Moreover $2(u^4+2u+1)-(u^2+1)(u+1)^2=u^4-2u^3-2u^2+2u+1>0$, as $u\ge3$. For equality let $\cY,\cY'\subseteq\F_q$ have $u$ elements. Let $A$ be the two-level code $(\F^{q}\ot\RS_{(u-1)/2}(\cY'))+(\RS_{(q+1)/2}(\F_q)\ot\RS_{(u+1)/2}(\cY'))$ on $\F_q\times\cY'$, and $A_-$ the same code with $\RS_{(q-1)/2}(\F_q)$. By Theorems~\ref{thm:dual} and~\ref{thm:dist}, $A^\perp$ is a scaling of $A_-$ and $d(A\setminus A_-)=\frac{q+1}{2}\cdot\frac{u+1}{2}$. With $B=\RS_{(u+1)/2}(\cY)$ and $B_-=\RS_{(u-1)/2}(\cY)$, Theorems~\ref{thm:quantum}(a) and~\ref{thm:minloc} give the code, since $d(A_-)\ge2$. It has the form \cite[Definition 12]{LLLLimp2026} with $m=2$, $s=1$ and $\delta_0=(u+1)/2$.
\end{proof}

\begin{remark}\label{rem:bandinside}
The code $A$ in the proof of part (c) belongs to a family. Let $\cP$ be a product of two line subsets with $s_1$ and $s_2$ points, in the variables $X_1$ and $X_2$, let $h=1$ and $k_\sigma(t)>0$, and put $x=\lceil t/(\ell+1)\rceil$. Let $\Omega$ be the set in \eqref{eq:ksigma}, let $b_0$ be the least degree in $X_2$ of its elements, and let $L$ consist of the monomials of degree less than $b_0$ in $X_2$ and of those with degree in $X_2$ between $b_0$ and $s_2-1-b_0$ and with $\sigma(M)\ge x$. Then $L$ is decreasing and $L^\perp=L\setminus\Omega$; here the convexity of $x/(b+1)+x/(s_2-b)$ in $b$ excludes monomials with $\sigma(M)<x$ and $\sigma(M^*)<x$ in these degrees. In the lexicographic ordering that compares the degrees in $X_2$ first, the leading monomial of a word of $C(L)\setminus C(L^\perp)$ is of the second kind, so $d(C(L)\setminus C(L^\perp))\ge x$ by the footprint bound. Hence Theorem~\ref{thm:decchain}\textup{(a)} gives a code with $k=k_\sigma(t)$. By \eqref{eq:relative}, applied to $C(L^\perp)\subsetneq C(L)$, its distance is $(\ell+1)\,d(C(L)\setminus C(L^\perp))\ge(\ell+1)x\ge t$, although the chain of Corollary~\ref{cor:ksigma} need not satisfy the condition stated there.
\end{remark}

Passing from the grid to the curve lowers the distance by $(u^2-u)/2$ and the minimum locality by the same number. The distances are of order $u^4/4$, while the localities are of order $u^2/2$ and $u/2$. Relative to the length, the loss in distance is $(u^2-u)/(2u^4)$ and tends to zero, and so does the ratio $(u+1)/(u^2+1)$ of the localities. Here $q$ grows with $u$. Table~\ref{tab:matched} shows the first cases. Both codes are impure, and for the localities $(r,r)$ with $r=\rmin$ of the proposition both exceed the pure bound, the grid code by more (excess $16$ against $1$ for $u=3$). Exceeding the pure bound is thus not what separates them. The grid code is optimal for the bound \eqref{eq:part}; the curve code is not, since for it $\kpart=u^2-u+1$, and the bound is still $u^2-u-1>1$ when $d$ is replaced by $d+1$. What the curve code offers is the smaller locality. Among the codes of \cite[Definition 12]{LLLLimp2026} over $\F_q$ of length $q^2$ whose rows have $u$ points, the code of part (c) has the largest distance; for large $u$ the curve code has about twice this distance.

\begin{table}[htbp]
\centering\small
\begin{tabular}{@{}rrrrrrrr@{}}
\toprule
& & \multicolumn{2}{c}{Grid $\F_q\times\F_q$} & \multicolumn{2}{c}{Three lines} & \multicolumn{2}{c}{$H_u\times T_u$}\\
\cmidrule(lr){3-4}\cmidrule(lr){5-6}\cmidrule(lr){7-8}
$q$ & $n$ & $d$ & $\rmin$ & $d$ & $\rmin$ & $d$ & $\rmin$\\
\midrule
9 & 81 & 25 & 5 & 20 & 2 & 22 & 2\\
25 & 625 & 169 & 13 & 117 & 3 & 159 & 3\\
49 & 2401 & 625 & 25 & 400 & 4 & 604 & 4\\
81 & 6561 & 1681 & 41 & 1025 & 5 & 1645 & 5\\
\bottomrule
\end{tabular}
\caption{Proposition~\ref{prop:matched}: codes with equal $q$, $n$ and $k=1$. The code on three lines is the one of part (c) that attains the bound.}\label{tab:matched}
\end{table}

\section{Concluding remarks}\label{sec:conclusion}
Several questions remain. The minimum locality for whole-curve recovery sets is open in general, and so is the minimum locality for $\delta>d(B)$, which \cite{LLLLimp2026} treats for products of lines. For chains the two bounds for the distance in Theorem~\ref{thm:decchain} can differ, and we have no general formula for the distance in that case. The codes that attain the bound \eqref{eq:part} use Reed--Solomon or parity-check codes on the first factor; our other codes on curves stay below it, also with chains. In the Hermitian construction the chains of decreasing sets of Section~\ref{sec:mlexamples} have the largest dimension among all such chains with at least the same lower bound for the distance, because \eqref{eq:F} is preserved when the sets are enlarged; whether chains whose distance exceeds this bound do better is open, and a description of the decreasing sets on curves that satisfy \eqref{eq:F} is missing. With a curve in the row direction the Hermitian construction gave us only pure codes (Remark~\ref{rem:general}). The one-factor requirements are few, so other curves and other decreasing monomial sets can be used. Finally, classical availability and hierarchical locality \cite{HMM2018,TT2026,MMM2024,HMM2025} suggest further geometric constructions, but their transfer to quantum codes is not automatic; see \cite{GKT2026,BGL2025,SRBB2026,KMS2026}.

\section*{Declaration on the use of artificial intelligence}
The main ideas of this work are due to the authors. The mathematical material and its presentation were developed in an integrated process involving the authors and the generative AI tools ChatGPT 6.2 Astra (OpenAI), Claude Fable 5.2 and Claude Opus 5 (Anthropic) and Gemini 4.0 Neon (Google), in the versions available up to December 2026. These tools assisted in exploring mathematical arguments, developing and checking proofs and examples, examining the literature, and drafting and revising the text. Responsibility for the mathematical content, references and final manuscript rests with the authors.

\end{document}